\documentclass[11pt, a4paper]{article}
\usepackage[a4paper, margin=2.5cm]{geometry}
\usepackage[T1]{fontenc}
\usepackage[utf8]{inputenc}
\usepackage{lmodern}
\usepackage[english]{babel}
\usepackage{microtype}
\usepackage{amsmath}
\usepackage{booktabs}
\usepackage[section]{placeins}
\usepackage{array}
\usepackage{tabularx}
\usepackage{xcolor}
\usepackage{graphicx}
\usepackage{tikz}
\usepackage{authblk}
\usepackage{hyperref}

\definecolor{accent}{RGB}{24, 72, 118}
\hypersetup{
    colorlinks=true,
    linkcolor=accent,
    citecolor=accent,
    urlcolor=accent,
    pdftitle={When Does Structure Earn Its Cost? Graph Paths, Model-Guided Flat Search and the Judge in Multi-Hop Fact-Checking},
    pdfauthor={Martin Pavlíček, Martin Kotyrba, Eva Volná}
}
\newcommand{\runid}[1]{{\ttfamily\hyphenchar\font=`\-\relax #1}}

\title{\textbf{When Does Structure Earn Its Cost? Graph Paths, Model-Guided Flat Search and the Judge in Multi-Hop Fact-Checking}}
\author[1,2]{Martin Pavlíček\thanks{Corresponding author: \texttt{martin.pavlicek@osu.cz}}}
\author[2]{Martin Kotyrba}
\author[2]{Eva Volná}
\affil[1]{Institute for Research and Applications of Fuzzy Modeling, University of Ostrava, 30.~dubna 22, 701~03 Ostrava, Czech Republic}
\affil[2]{Department of Informatics and Computers, Faculty of Science, University of Ostrava, 30.~dubna 22, 701~03 Ostrava, Czech Republic}
\date{14 December 2026}

\begin{document}
\maketitle

\begin{abstract}
A fact-checker can retrieve every passage needed for a claim and still discard a bridge when ranking passages individually. We compare independent ranking and chain reservation when selecting eight passages from the same forty candidates. On three held-out fictional worlds of 1,000 passages each, reserving the best path in a graph extracted from text raises complete multi-hop evidence recovery from 14.6\% to 88.5\%. Recovery falls to 57.3\% when three fixed rewrites remove familiar relation cues. On 400 HoVer claims requiring three or four Wikipedia pages, a name graph without alias resolution and model-guided flat search nominate complete evidence for 84.0\% and 83.5\% of claims respectively. With MiniLM, reservation raises recovery from 40.5\% to 49.2\% for the graph and from 40.2\% to 72.2\% for model-guided search. Replacing MiniLM with BGE for final selection reduces the reservation gain for guided search from 32.0 to 16.5 points and for the graph from 8.8 to 2.2 points. The graph uses less cumulative language-model time beyond about 383 queries per complete build at the observed rates, but the recovery gap remains. On the same stored HoVer packets, the accuracy advantage of model-guided search over hybrid retrieval rises from 2.2 points with a 9B judge to 13.0 with a reasoning 27B judge. The paired change is 10.8 points (95\% interval 5.8 to 16.0).
\end{abstract}


\section{Introduction}

A fact-checker can miss a deciding passage during search, discard it during ranking or misread it when judging the claim. Our earlier disinformation annotation pipeline combined detectors and returned a verdict with cited evidence and a rationale \cite{pavlicek2026pipeline}. In a separate retrieval study \cite{retrievalstudy}, a single hybrid retrieval pass delivered complete reference evidence for 226 of 228 evidence-bearing claims when the store held annotation-selected documents. Against the full source collections (20.8 million Wikipedia passages and 55.0 million archived web passages) the accuracy of the same pass fell by 17 to 29 points, and adaptive controllers and a tool agent spent two to nine times as many model calls without recovering the loss.

Our Tribunal study held the evidence fixed on 300 AVeriTeC claims and varied the judges and their roles \cite{tribunalstudy}. Here we ask a related question. When a search method delivers more complete evidence, how much does the choice of judge affect the resulting gain in verdict accuracy?

An earlier graph-assisted search in the same project returned the same ordered packets as re-ranked dense retrieval on all 293 claims, despite a candidate budget of up to 70 passages against 40. Two different failures can produce this result. The graph may miss a bridge passage, or the final ranking may discard it. For the claim \emph{The founder of Acme was born in the Valen region}, the sentence \emph{Alder is a city in the Valen region} becomes useful once another passage establishes the founder's birthplace. A score computed against the claim alone can miss that connection.

We test these explanations by crossing two ways of finding bridges (iterative flat search and paths through source-linked statements) with two ways of choosing the final passages (ranking each against the claim and reserving slots for a chain). A generated corpus gives us the exact reference passages and lets us vary the number of distractors. For statements about office holders, we also test whether restricting the search to the requested year helps.

A generated corpus has a cost that the design must face. The text is rendered from a graph, so a search over that same graph is close to an oracle. We therefore treat the curated graph as a ceiling and take as the informative arm a graph that a language model extracts from the passages, with entity names merged by string rules and no alias table. We also test retrieval on Wikipedia paragraphs and compare judges on the same saved packets. We compare verdicts under two further conditions: a packet that holds the reference passages, and no packet at all.

\subsection{Research questions}
\begin{itemize}
    \item \textbf{RQ1 (flat against graph).} Under the same candidate pool (40 passages) and packet (8 passages), how do flat search and graph search compare in complete evidence recovery and in verdict accuracy on single-hop, multi-hop and temporal claims?
    \item \textbf{RQ2 (nomination against selection).} Is a gain due to what the graph nominates, or to keeping a path together when the packet is filled? Does the same selection rule help a flat iterative search?
    \item \textbf{RQ3 (distractor density).} Does the answer change when the corpus grows from 1,000 to 10,000 passages, the added passages being distractors about the same and similarly named entities?
    \item \textbf{RQ4 (curated against extracted).} How much of the graph's effect survives when the curated graph is replaced by one extracted from the passages by a language model?
\end{itemize}

\section{Background and related work}

\subsection{Flat retrieval}
Evidence retrieval for fact-checking \cite{guo2022} commonly combines lexical matching by BM25 \cite{robertson2009} with single-vector dense retrieval \cite{karpukhin2020,nussbaum2025}, merges the two rankings by reciprocal rank fusion \cite{cormack2009} and orders the candidates with a cross-encoder before the passages are given to a generative model \cite{lewis2020}. Lexical search is strong on rare names and exact figures; a dense encoder bridges paraphrase. A fusion of the two beats either alone on standard retrieval collections, and a tuned convex combination of scores has been found better than rank fusion \cite{bruch2023}; we keep rank fusion because it has no parameter to tune. Late-interaction encoders keep one vector per token and compare tokens of the query and the passage; we describe this view in Section~\ref{sec:example} but did not run it (Section~\ref{sec:limits}).

\subsection{Retrieval in several steps}
A claim that needs a chain of passages can be served without a graph by searching more than once. IRCoT lets a language model write the next reasoning sentence from the passages gathered so far and uses that sentence as the next query, which raised retrieval recall by 11 to 21 points over one-step retrieval on four multi-hop question-answering sets with GPT-3 and BM25 \cite{trivedi2023}. For fact verification, a retriever that scores documents jointly with the sentences already retrieved, guided by a natural-logic proof, was evaluated on FEVER and HoVer \cite{aly2022}. Our flat iterative arm belongs to this family in its simplest form: the next query is the claim with the passages found so far appended, and no model writes it. It is the flat counterpart against which the graph's nominations are measured, and arm A7r tests follow-up queries written by a language model.

\subsection{Graph-assisted retrieval}
Graph-based retrieval-augmented generation builds a graph from the corpus and uses it to reach passages that the query does not resemble: community summaries in GraphRAG \cite{edge2024}, personalised PageRank over an extracted graph in HippoRAG \cite{gutierrez2024}, and retrieval of extracted entities and relations with their one-hop neighbours in LightRAG \cite{guo2025}. Think-on-Graph 2.0 alternates steps over a knowledge graph with retrieval from the documents of the entities reached \cite{ma2025}. Systematic comparisons \cite{han2025,xiang2026,zhou2025} report a split by task: flat retrieval matches or beats graph methods on single-hop factual questions, and graph methods gain mainly on questions that need several passages. HippoRAG~2 starts from the same observation, that structure-augmented methods fall below strong embedding retrievers on simple factual questions, and answers it by adding passage nodes to the graph and falling back to dense retrieval when no extracted triple matches \cite{gutierrez2025}. In all of these the graph is extracted by a language model and its quality is not separated from the retrieval method built on it. Extracted graphs carry redundant entities and unreliable relations, and removing both automatically improves question answering \cite{zheng2025less}; removing triples from a knowledge graph lowers the performance of the methods that rely on it \cite{zhou2025evaluating}. We separate graph quality from the method by running the same path search on a curated and on an extracted graph, and we measure which hand corrections return the most.

\subsection{Keeping a chain together}
That a bridge passage must not only be found but also survive the ranking has been observed for question answering. A study of iterative retrieval in graph-based systems concludes that effectiveness depends on whether bridge evidence is promoted into leading positions and not only on recall \cite{guo2025beyond}. Three recent methods act on it. BridgeRAG ranks a later-hop candidate by its use given the bridge passage already retrieved, with a language model as the scorer and no graph \cite{bacellar2026}. A coverage-aware final ranking selects a set of passages that together cover the information still missing \cite{yun2026}. HyperPathsRAG, the closest to our graph arms, matches the sub-questions of a decomposed question jointly to a hypergraph, scores whole paths by how completely they cover the chain and gives the answering model the paths in reasoning order; it is evaluated within the candidate pool released with each question \cite{zhu2026}. For multi-hop fact verification, reasoning paths have been modelled as graphs built for each claim, with trained components \cite{zheng2025reasoning}.

Selecting evidence by path is therefore not new, and we do not claim it. Our reserved path is a plain version of it without a language model at query time. What these works do not separate, and what the present study measures, is the share of the graph's nominations against the share of the packet rule, with the same two rules applied to a flat search; the same path search on a curated and on an extracted graph over one corpus; and the verdict, with a reference packet as its bound.

\subsection{Graphs in fact-checking}
Graphs enter fact-checking in three different places. The first is the verifier: GEAR \cite{zhou2019} and KGAT \cite{liu2020} connect the evidence sentences already retrieved for a claim in a graph and aggregate over it; the graph there is not an index of the corpus. The second is the claim: GraphCheck turns a multi-hop claim into a graph of triplets with unnamed intermediate entities and fills them by repeated retrieval \cite{jeon2025}, and ClaimPKG has a small model write pseudo-subgraphs of the claim that are then matched to a knowledge graph \cite{pham2025}. The third is the knowledge source: FactKG verifies claims against DBpedia, and its graph baseline is worse than a claim-only model on its multi-hop claims \cite{kim2023}; ClaimsKG \cite{tchechmedjiev2019} and CimpleKG \cite{burel2024} are knowledge graphs of published fact-checks linked to entities. Our graph is of the third kind, but it indexes the passages of the evidence store itself, and what it returns is passages.

\subsection{Statements and qualifiers}
Hyper-relational knowledge graphs attach qualifiers to a main triple \cite{galkin2020}. HyperGraphRAG stores extracted descriptions as nodes connected to their participants and retrieves them alongside text chunks \cite{luo2025}. We use a bipartite graph to keep a statement's roles, validity period and source together. The comparison concerns the passages delivered to the judge.

\subsection{Time, and evidence that is present but not used}
On MultiFC, choosing a temporal ranking of web snippets separately for each fact-checking site improved verdict micro-F1. Applying a single ranking across sites gave small, inconsistent changes \cite{allein2021}. We use time as the period during which a stated fact held, to exclude observations about another period. Graph retrieval with valid time exists for question answering: TG-RAG stores the same fact at different times as distinct edges and retrieves within the temporal scope of the query \cite{han2025temporal}, and IA-RAG represents facts as intervals and retrieves under the constraints of an interval algebra \cite{wang2026}. Our interest is in what such pruning does to a verdict when no stated period covers the year of the claim.

Finding the evidence does not settle the verdict. Fact-checking models often fail to recognise that evidence is insufficient \cite{atanasova2022}, and in question answering smaller models abstain or err even when the context is sufficient \cite{joren2025}. We therefore measure recovery separately from accuracy and include a control with the reference passages.

\section{The source-linked graph}

The lexical, dense and graph indexes cover the same passages. The graph for the generated worlds adds three kinds of record.
\begin{enumerate}
    \item \textbf{Entity nodes}: a person, organisation, city or region, with a type and a canonical name.
    \item \textbf{Name forms}: the surface forms under which an entity appears (short name, title with surname, abbreviation). One form may belong to several entities.
    \item \textbf{Observation nodes}: one statement each, with a relation type, the participating entities in named roles, an optional valid time, and the identifier of the passage that states it. The evaluated relations have two roles. Some distractor events have one.
\end{enumerate}
A path alternates between entity and observation nodes. Each observation points back to its source passage, so the search can nominate those passages as a group. Separate observations can record successive holders of the same office. The schema could accommodate additional roles, but we do not test the effect of higher arity. Except for the separate path-note experiment, the judge receives only the passages.

\subsection{A worked example}\label{sec:example}

\newcommand{\exampleclaim}{The founder of Vensen was born in Quinsen region.}
\begin{table}[t]\centering\small
\caption{Entity nodes of the example. The passages use any of the name forms.}\label{tab:example-entities}
\begin{tabularx}{\textwidth}{@{}lllX@{}}\toprule
Node & Type & Name & Other forms \\ \midrule
E1 & org & Vensen Corp & Vensen; the Vensen group \\
E2 & person & Zelbel Lanpelmar & Z. Lanpelmar; Dr Lanpelmar; Lanpelmar \\
E3 & city & Borbor & City of Borbor; Borbor municipality; Borbor town \\
E4 & region & Quinsen region & Quinsen province; the Quinsen territory; Quinsen \\
E5 & person & Marsalor Ilquindra & M. Ilquindra; Dr Ilquindra; Ilquindra \\
\bottomrule\end{tabularx}\end{table}

\begin{table}[t]\centering\small
\caption{Observation nodes of the example with their role edges, valid time and source passage. O1 to O3 are the path the claim needs; the further rows are other observations about the same entities.}\label{tab:example-observations}
\begin{tabularx}{\textwidth}{@{}lllX@{}}\toprule
Node & Relation and roles & Valid & Source passage \\ \midrule
O1 & founded by; organisation: E1, founder: E2 & -- & The founder of Vensen Corp is Dr Lanpelmar. Local papers reported the matter in 1993. \\
O2 & born in; person: E2, birthplace: E3 & -- & Zelbel Lanpelmar is a native of City of Borbor. The record was entered in the public register in 1991. \\
O3 & located in; city: E3, region: E4 & -- & Quinsen includes Borbor town within its borders. Local papers reported the matter in 2000. \\
O4 & led by; organisation: E1, leader: E5 & 2005--2009 & From 2005 to 2009, Vensen was headed by M. Ilquindra. The archive file on this was last reviewed in 2001. \\
\bottomrule\end{tabularx}\end{table}

\begin{figure}[t]\centering
\includegraphics[width=0.5\textwidth]{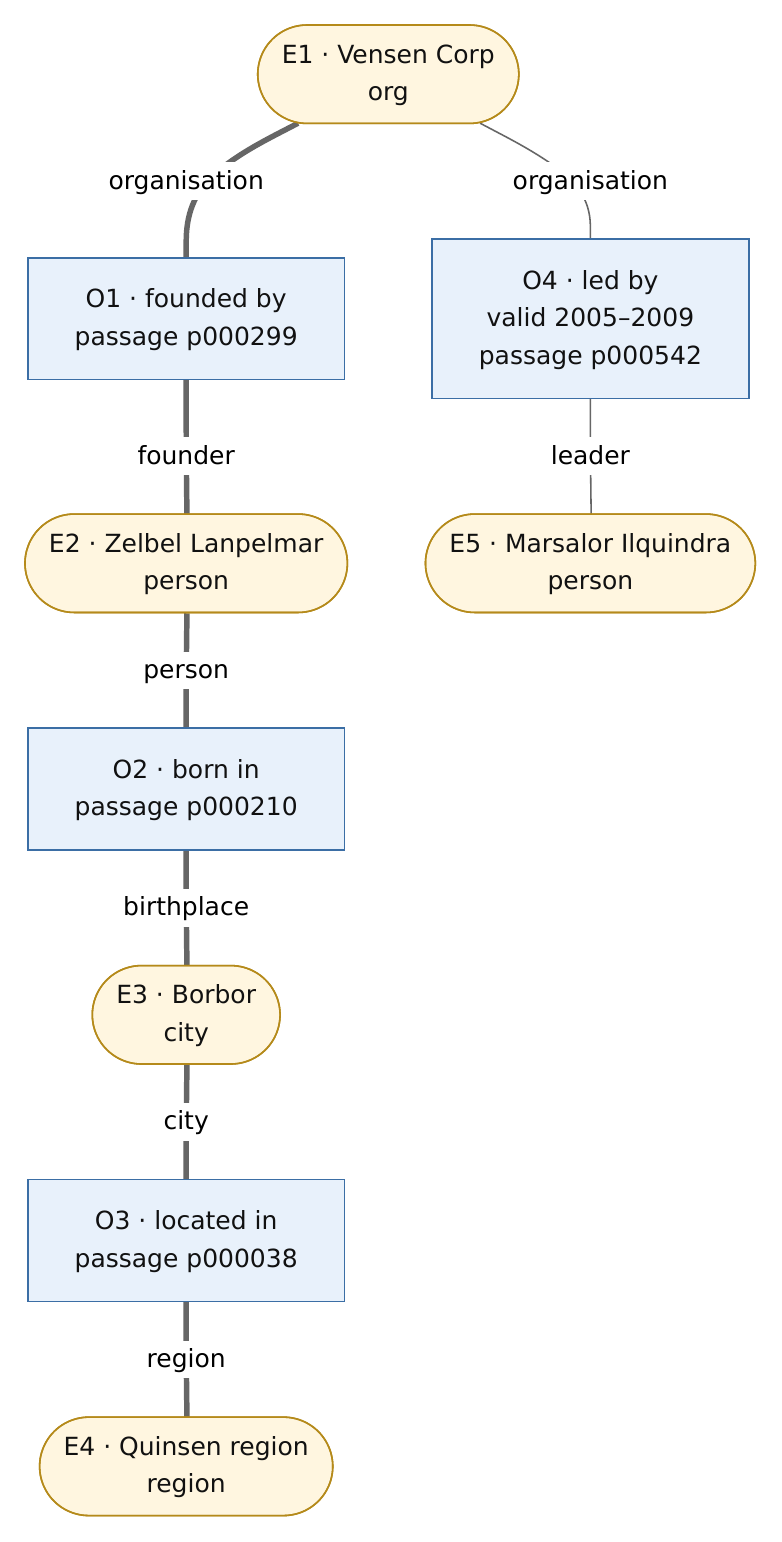}
\caption{The example as a graph. Rounded boxes are entity nodes, square boxes are observation nodes; an edge is one role. An observation may have two participants and a valid time, or one participant, and it points at the passage that states it (Table~\ref{tab:example-observations}).}\label{fig:example}
\end{figure}

\begin{figure}[t]\centering
\includegraphics[width=\textwidth]{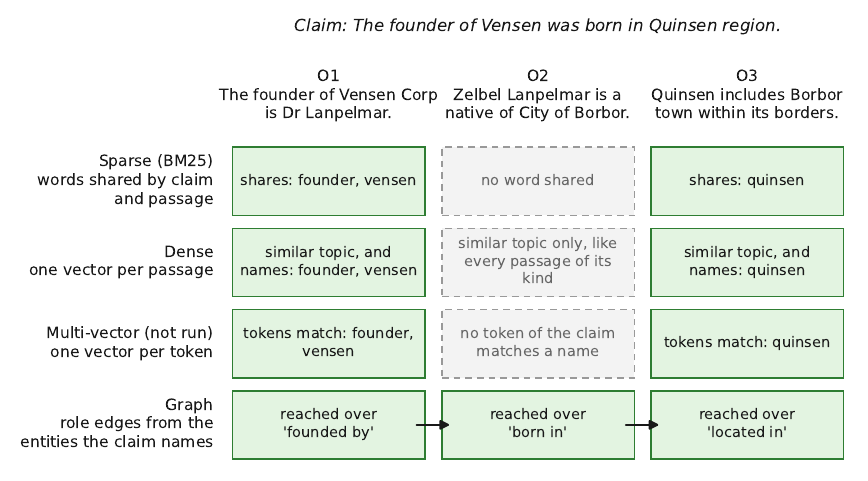}
\caption{How each view can reach the three passages of the example. Sparse and multi-vector search match words or tokens of the claim, dense search matches the topic of a passage, and the graph follows role edges from the organisation to the region. The words listed are those the claim and the passage share. The drawing explains the mechanisms; Table~\ref{tab:example-views} gives what the arms returned.}\label{fig:example-views}
\end{figure}

\begin{table}[t]\centering\small
\caption{The first four packet passages of each view for the example claim, 1,000 passages. A passage of the needed path is marked with its observation node; the last column counts the path passages among all eight.}\label{tab:example-views}
\begin{tabularx}{\textwidth}{@{}lXc@{}}\toprule
View & First four passages of the packet & Path \\ \midrule
Sparse (BM25) & \textbf{[O1]} The founder of Vensen Corp is Dr Lanpelmar. Halcor Quinmirkel served as chief executive of Vensen Corp between 2010 and 2012. From 2005 to 2009, Vensen was headed by M. Ilquindra. Elalbren held the governorship of the Quinsen territory between 2005 and 2010. & 1/3 \\ \addlinespace
Dense & \textbf{[O1]} The founder of Vensen Corp is Dr Lanpelmar. Halcor Quinmirkel served as chief executive of Vensen Corp between 2010 and 2012. From 2005 to 2009, Vensen was headed by M. Ilquindra. Elalbren held the governorship of the Quinsen territory between 2005 and 2010. & 1/3 \\ \addlinespace
Hybrid, re-ranked & \textbf{[O1]} The founder of Vensen Corp is Dr Lanpelmar. Halcor Quinmirkel served as chief executive of Vensen Corp between 2010 and 2012. From 2005 to 2009, Vensen was headed by M. Ilquindra. Elalbren held the governorship of the Quinsen territory between 2005 and 2010. & 1/3 \\ \addlinespace
Graph, re-ranked & \textbf{[O1]} The founder of Vensen Corp is Dr Lanpelmar. Halcor Quinmirkel served as chief executive of Vensen Corp between 2010 and 2012. From 2005 to 2009, Vensen was headed by M. Ilquindra. Elalbren held the governorship of the Quinsen territory between 2005 and 2010. & 1/3 \\ \addlinespace
Graph, reserved path & \textbf{[O1]} The founder of Vensen Corp is Dr Lanpelmar. \textbf{[O2]} Zelbel Lanpelmar is a native of City of Borbor. \textbf{[O3]} Quinsen includes Borbor town within its borders. Halcor Quinmirkel served as chief executive of Vensen Corp between 2010 and 2012. & 3/3 \\ \addlinespace
\bottomrule\end{tabularx}\end{table}

\begin{table}[t]\centering\small
\caption{The same observations as the language model extracted them from the passages. Names are copied from the text and merged afterwards by string rules.}\label{tab:example-extracted}
\begin{tabularx}{\textwidth}{@{}llXXl@{}}\toprule
Node & Relation & First name & Second name & Years \\ \midrule
O1 & founded by & Vensen Corp & Dr Lanpelmar & -- \\
O2 & born in & Zelbel Lanpelmar & City of Borbor & -- \\
O3 & other & Quinsen & -- & -- \\
O4 & led by & Vensen & M. Ilquindra & 2005--2009 \\
\bottomrule\end{tabularx}\end{table}

Consider the claim \textit{\exampleclaim} It is true in the generated world, and three passages are needed to show it. Table~\ref{tab:example-entities} lists the entity nodes involved, Table~\ref{tab:example-observations} the observation nodes with their roles and source passages, and Figure~\ref{fig:example} draws them. Figure~\ref{fig:example-views} sets the four views side by side.

The four views see this claim differently.
\begin{itemize}
    \item \textbf{Sparse.} BM25 scores passages by the words they share with the claim. The first passage of the path shares the organisation's name and the last shares the region's name, if the passage happens to use the same form of it. The middle passage shares neither: it names a person and a city that the claim does not mention.
    \item \textbf{Dense.} One vector per passage captures that a passage is about founding, or about a birthplace, but all passages about birthplaces lie close together, and nothing ties the right one to this organisation.
    \item \textbf{Multi-vector.} A late-interaction encoder would compare each token of the claim with each token of the passage, which sharpens matching of names and years inside one passage. It still compares the claim with one passage at a time, so it has the same blind spot for the middle passage. This view was not run.
    \item \textbf{Graph.} The claim's mentions are linked to entity nodes through the name forms; from the organisation a path over \textit{founded by}, \textit{born in} and \textit{located in} reaches the region. The path names three observation nodes and so three passages, including the middle one.
\end{itemize}
Table~\ref{tab:example-views} shows what each view that was run placed in the packet for this claim, and Table~\ref{tab:example-extracted} shows the same observations as the language model extracted them.

\section{The generated corpus}

Public multi-hop collections such as HotpotQA \cite{yang2018} and HoVer \cite{jiang2020} are built on Wikipedia, which a language model has read, and their reference annotations are incomplete. What a model remembers from pre-training is one of the channels through which a fact-checking evaluation hands it the answer \cite{lu2026}. We generate corpora from seeded fictional worlds instead. Six seeds give six worlds. Worlds 1 to 3 served the development of the study: every rule and prompt that was changed after results had been seen was changed on them. The main confirmation used new test claims from worlds 4 to 6 under the rules fixed on worlds 1 to 3. Subsequent comparisons reused those claims.

\subsection{World and passages}
A world has 30 regions, 90 cities, 200 persons and 120 organisations. Six relations carry the claims: an organisation is \textit{founded by} a person and \textit{headquartered in} a city, a person is \textit{born in} a city, a city is \textit{located in} a region, an organisation is \textit{led by} a person and a region is \textit{governed by} a person, the last two in three consecutive periods with stated years. A quarter of the persons have no recorded birthplace and a quarter of the organisations no recorded founder, which supplies claims that cannot be decided.

Each observation becomes one passage of two sentences. The first states the observation in one of several phrasings and writes each entity in a form other than its canonical name in 70\% of mentions. The second is a filler with an unrelated year. A world has about 695 such core passages.

\subsection{Distractors}
Distractors are of three kinds: the same six relations about a shadow world five times as large; four further relations about the core entities that no claim asks about (a person \textit{studied in} a city, an organisation has a \textit{branch in} a city, a person \textit{advised} an organisation, a city is \textit{twinned with} a city); and events with one participant. Fifteen per cent of the core entities share their name with a shadow entity of another type, and the passages about these namesakes stand first among the distractors, so that they are already in the smaller corpus. The corpus of 1,000 passages is the core passages and the first distractors of a fixed list; the corpus of 10,000 passages continues the same list.

\subsection{Claims}
Each world has 120 test claims and 60 development claims, in three strata of equal size (Table~\ref{tab:strata}). Labels are in the proportion two supported, two refuted, one without enough information. A refuted claim replaces the last entity of a true statement by another of the same type; its reference passages are those that establish the true value. A claim without enough information asks for a link the world does not record, or for a year before the first recorded period; it has no reference passages, and the passages of the earlier links exist. Each set of three worlds has 360 test claims, 288 of them with reference passages.

\begin{table}[ht]
\centering\small
\caption{Claim strata.}
\label{tab:strata}
\begin{tabularx}{\textwidth}{@{}lXX@{}}
\toprule
Stratum & Form & Reference passages \\
\midrule
Single-hop & One relation: \textit{X was founded by Y.} & The passage stating it \\
Multi-hop & A chain of two or three relations: \textit{The founder of X was born in region Z.} & Every passage of the chain \\
Temporal & An office holder in a given year: \textit{In 2014, X was led by Y.} & The passage of the period that covers the year \\
\bottomrule
\end{tabularx}
\end{table}

\section{Protocol}

\subsection{Fixed conditions}
Within each comparison we fix the corpus and judge and allow at most 40 final candidates and eight packet passages. Follow-up searches can inspect additional hits before forming the final pool. The arms differ in computation. The judge is Qwen~3.5 with 9.7 billion parameters (Table~\ref{tab:models}), run locally at temperature 0 with its answer constrained to a JSON schema: one of three verdicts and the numbers of the passages relied on. Its prompt states the naming conventions of the registry and that each relation has one value at a time. The prompt was fixed on development claims of worlds 1 to 3 with reference packets before any test claim was judged, and was not changed afterwards.

\subsection{Models and software}
Table~\ref{tab:models} lists the models used in the original experiments and the re-ranking check in Section~\ref{sec:bge}. All of them ran on one machine (NVIDIA DGX Spark, GB10, 128~GB of unified memory), one call at a time. The language models were served by Ollama in 4-bit quantisation (Q4\_K\_M) with temperature 0, seed 42, a context of 8,192 tokens, thinking switched off and the answer constrained to a JSON schema; the same settings hold for extraction, for the flat arms with the model in the loop and for judging. Where the two larger judges are reported with reasoning, thinking was switched on and the limit on the answer raised to 4,000 tokens, with nothing else changed. In the text ``the 9B model'' or ``the 9B judge'' is Qwen~3.5 9B, ``the 27B judge'' is Qwen~3.8 27B, and Qwen~4 is called by its name, because its size is of another kind: it is a mixture of experts whose library label is 35B-A3B, with 256 experts of which 8 are used for each token, about three billion active parameters, and 56.4 billion parameters in all as the server reports them. The encoder and the original re-ranker were loaded with sentence-transformers 5.6.0 (PyTorch 2.12.1, transformers 5.12.1) from pinned revisions. The encoder is the variant of Nomic Embed whose supervised training mixture excludes FEVER \cite{nussbaum2025}; queries and passages carry its task prefixes, vectors have 768 dimensions and are compared by exact cosine. The sparse view is BM25 with $k_1=1.2$ and $b=0.75$ over lower-cased word tokens without stop words; rank fusion uses the constant 60.

\begin{table}[ht]
\centering\small
\caption{Models. Tags are Ollama library tags with the first twelve characters of the model identifier; revisions are Hugging Face commit hashes, shortened.}
\label{tab:models}
\begin{tabularx}{\textwidth}{@{}>{\raggedright\arraybackslash}p{3.4cm}>{\raggedright\arraybackslash}Xl@{}}
\toprule
Role & Model & Served by \\
\midrule
Judge, extractor, model in the flat arms & Qwen 3.5, 9.7B parameters, Q4\_K\_M; tag \texttt{qwen3.5:9b} (\texttt{6488c96fa5fa}) & Ollama 0.35.1 \\
Larger judge (``27B'') & Qwen 3.8, 27.3B parameters, Q4\_K\_M; tag \texttt{qwen3.8:27b} (\texttt{aaee06c39dcf}) & Ollama 0.35.1 \\
Second larger judge (``Qwen~4'') & Qwen 4, label 35B-A3B (mixture of experts, 8 of 256 experts per token; 56.4B parameters in all), Q4\_K\_M; tag \texttt{qwen4:latest} (\texttt{2590105c1e3f}) & Ollama 0.40.21 \\
Dense encoder & \runid{nomic-ai/nomic-embed-text-v1-ablated}, revision \texttt{7d948905} & sentence-transformers \\
Re-ranker & \runid{cross-encoder/ms-marco-MiniLM-L-6-v2}, revision \texttt{c5ee24cb} & sentence-transformers \\
Re-ranker (replay) & \runid{BAAI/bge-reranker-v2-m3}, revision \texttt{953dc6f6} & transformers 5.12.1 \\
\bottomrule
\end{tabularx}
\end{table}

\subsection{Arms}
\begin{figure}[ht]
\centering
\includegraphics[width=0.84\textwidth]{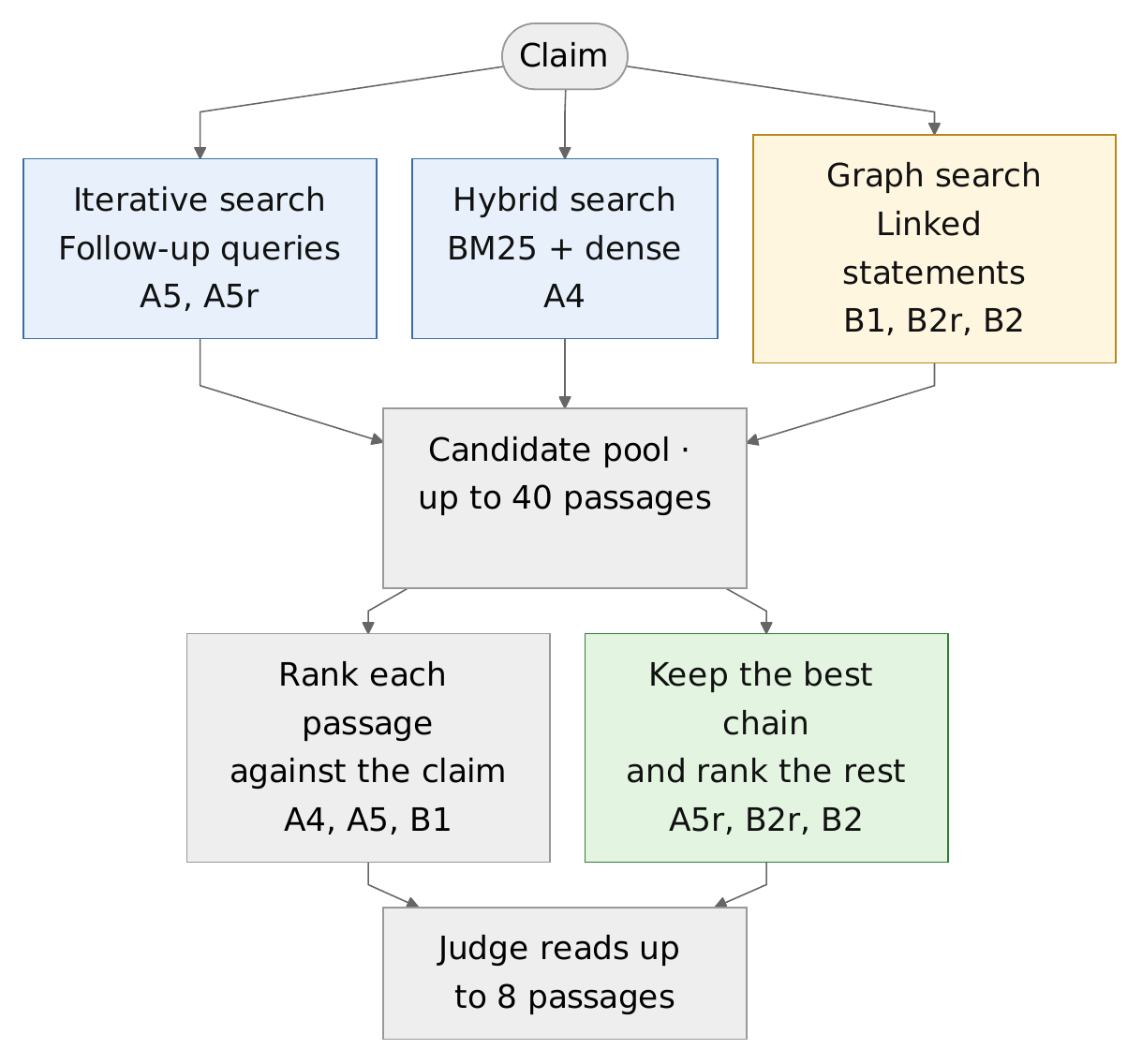}
\caption{The two steps in which the arms differ. Bridge passages are nominated by a flat iterative search or by graph paths and join the one-pass hybrid candidates in a pool. The packet is then filled either by re-ranking every passage against the claim, which can drop a bridge passage, or with slots reserved for the best chain or path.}
\label{fig:selection}
\end{figure}

Table~\ref{tab:arms} lists the arms and Figure~\ref{fig:selection} shows the two steps in which they differ. A1, A2, A4n and A4 are one-pass flat arms. A5 adds two follow-up rounds to the hybrid pass: the query of a round is the claim with the passages found so far appended, and no language model is called. A5r reserves packet slots for the best chain that A5 finds. B1 adds the passages of graph paths to the pool and lets the cross-encoder choose; B2r reserves slots for the passages of the best path; B2 in addition does not walk a dated observation whose period does not cover the year in the claim. The pairs A5/A5r and B1/B2r differ only in how the packet is filled, and the pairs A5/B1 and A5r/B2r only in what nominates the bridge passages.

Three further flat arms put the language model into the search, at the price of model calls for every claim. In A6r the model is shown the claim, the passages found so far and the twelve best hits for both together, and picks the next passage; this is done twice. In A7r the model writes a short follow-up query, and the best hit of that query is taken; also twice. A8r follows BridgeRAG \cite{bacellar2026} in outline: the best first-pass passage is the bridge, the model names entities and queries for the next fact, their hits form a pool of up to twenty, the model scores every candidate given the bridge, and score rank and retrieval rank are fused; the step is repeated once. It uses our 9B model and encoder and is not a reimplementation. In all three the passages the model leads to are reserved, as a graph path is.

\begin{table}[ht]
\centering\small
\caption{Retrieval arms (up to 40 candidates and eight passages). A denotes flat retrieval and B graph retrieval. The identifiers follow the experiment records. A3 is unused. The suffix r marks reservation. B2 retains B2r's reservation and adds time pruning. B2g also guards against losing the requested relation.}
\label{tab:arms}
\begin{tabularx}{\textwidth}{@{}lXX@{}}
\toprule
Arm & Candidates & Packet \\
\midrule
A1 & BM25 & Re-ranked against the claim \\
A2 & Dense & Re-ranked against the claim \\
A4n & Hybrid: rank fusion of A1 and A2 & Fusion order \\
A4 & Hybrid & Re-ranked against the claim \\
A5 & Hybrid and two follow-up rounds (up to 20 passages) & Re-ranked against the claim \\
A5r & As A5 & Best chain reserved (up to 3 slots), rest re-ranked \\
B1 & Graph paths (up to 20 passages) and hybrid & Re-ranked against the claim \\
B2r & As B1 & Best path reserved (up to 3 slots), rest re-ranked \\
B2 & As B2r, with pruning by valid time & As B2r \\
B2g & As B2, with a guard: if the pruned path no longer contains what the claim asks about, the path of B2r & As B2r \\
B3 & As B2g & As B2g, with a one-line note from the graph for the judge \\
A6r & Hybrid; the language model picks each next passage among twelve hits, twice & Picked passages reserved, rest re-ranked \\
A7r & Hybrid; the language model writes two follow-up queries & Best hit of each query reserved, rest re-ranked \\
A8 & Same final candidates as A8r on HoVer (exploratory) & Re-ranked against the claim \\
A8r & Hybrid; candidates proposed and scored by the language model given the bridge passage & Best candidate of each of two steps reserved, rest re-ranked \\
G & Reference passages, filled with A4 & Reference-evidence control \\
C & None & Claim-only control \\
\bottomrule
\end{tabularx}
\end{table}

\subsection{Path search}\label{sec:pathsearch}
The mentions of a claim are linked to entity nodes by the longest name form found in the claim; a form shared by two entities links to both. From each linked node the search walks up to three observations. A path $P$ is scored
\[
\text{score}(P) = e(P) + w_p\, c(P) + w_t\, t(P) - w_h\, |P| + 0.25\, d(P),
\]
where $e$ is 1 if the path joins two entities named in the claim and 0.5 if it ends at an entity of the type of another entity named in the claim, $c$ is the share of the relations cued by words of the claim (\textit{founder}, \textit{born}, \textit{governor}) that the path contains, $t$ the share of its dated observations whose period covers the year in the claim, $|P|$ the number of observations and $d$ the share of steps walked from the first role to the second. The weights $w_p$, $w_t$ and $w_h$ are chosen on development claims for each graph and corpus size. Pruning uses valid time only. An observation that contradicts the claim is evidence against it and is never removed for that reason. Pruning can leave no dated observation of the office the claim asks about, namely when no recorded period covers the year. Arm B2g therefore reserves the pruned path only if it still contains every relation cued by the claim, and otherwise the unpruned path.

\subsection{Curated and extracted graph}
The curated graph holds the generator's own observations for the passages of the corpus and the full table of name forms. It stands for a graph kept by editors and is a ceiling.

For the extracted graph the same Qwen~3.5 9B model reads each passage and returns one relation from the list of eleven, two names copied from the text and the years of an office. No table of name forms is given. Two names become one node when, after generic words such as \textit{city} or \textit{the} are dropped, the words of one are contained in the other. Abbreviations are therefore not linked to the full name, and entities that share a name are merged. The extraction prompt was repaired once on the development worlds, where its first version did not cover two phrasings and cut answers off at the output limit, and was then frozen. The extracted graph was built for both corpus sizes in worlds 4 to 6 with the repaired prompt, at 10,000 passages in a separate run; in the development worlds it was built at 1,000 passages and, for one world and with the first prompt, at 10,000.

\subsection{Simulated curation of the extracted graph}
We simulate two kinds of correction using the generator's records. Entity records, each with a type and the name forms of one entity, are added for the most often mentioned 10, 25, 50 and 100\% of the entities of a corpus; a name that is a form of exactly one recorded entity of the type its role requires becomes that entity's node. Separately, for each passage where the extractor returned no usable answer or the relation \textit{other}, the simulation substitutes the generator's observation with canonical names and valid years. The curve measures the retrieval gain achievable with correct records at each coverage level.

\subsection{A note from the graph for the judge}
Arm B3 gives the judge the B2g packet and one line read from the graph. The reading counts only a path that starts at an entity the claim names, follows every step from the first role to the second, contains every relation cued by the claim, and has at most located-in steps after them. The note names the packet passages on that path and says whether it ends at the entity the claim names or at a different entity of the same type; without such a path it says that the graph has no record of this kind for the entity the claim is about. The judge is told that the note comes from an automatic index and may be wrong, and that it decides from the passages. Elsewhere in this study the graph only nominates passages; in this arm it states a finding. The note is therefore also scored as a verdict by itself, so that the judge's own share can be seen.

\subsection{Development and confirmation}
The comparison of the arms A1 to B2, G and C was designed before any run. The first run, on worlds 1 to 3, led to four changes: the repair of the extraction prompt, the guard on pruning, the note in its present form (two earlier forms misled the judge on claims without a record), and the two flat arms in which the model picks a passage or writes a follow-up query. Results on worlds 1 to 3 obtained after such a change are development results. The run on worlds 4 to 6 was made with code and prompts frozen, and its record named beforehand which outcomes would count against the findings of the first run. Arm A8r was added after the confirmation run. The larger judges later received stored packets from the same test claims. Exploratory follow-ups reuse these claims to examine wording, store size, path weights, reservation in model-guided search, a second cross-encoder and differences between judges. We assess the retrieval changes without new verdicts. Appendix~\ref{app:repro} maps the analyses to the run records.

\subsection{Measures}
At the retrieval point, on claims with reference passages: complete recovery (every reference passage is in the packet), pool recall (every reference passage is in the pool) and eviction (in the pool, not in the packet). At the verdict point, on all test claims: accuracy, with a failed call counted as wrong. We pair outcomes by claim and estimate 95\% intervals from 10,000 bootstrap draws. The main paired comparison tables also give exact McNemar tests. The claims of the three worlds of a run are pooled, and the intervals treat claims as independent although the claims of one world share entities and paths; per-world figures are given where the worlds differ. For the exploratory contrasts we report unadjusted percentile intervals. Each bootstrap draw samples claims with replacement and keeps all measurements for a claim together. These intervals describe variation among claims in the observed stores. They do not measure variation across new worlds or control the error rate across all comparisons.

\section{Results}\label{sec:confirm}

The main results are those of the confirmation run on worlds 4 to 6: 360 test claims, 288 with reference passages, 3,000 extraction calls and 3,829 distinct judge calls, none of which failed. With no passages the judge answered that there is not enough information for every claim (arm C, 20.0\% accuracy, the share of such claims), consistent with abstention when no evidence is provided. The record of the run named beforehand four outcomes that would count against the findings of the development run: flat arms with the model in the loop recovering as many chains as the extracted graph; graph nominations that are re-ranked recovering clearly more than the hybrid arm; guarded pruning below no pruning in accuracy; and the note lowering accuracy on claims without enough information. The third occurred in the observed accuracies. At 1,000 passages guarded pruning scored 73.6\% against 74.2\% without pruning for both graphs. The paired differences were $-0.6$ points, with intervals of $-1.7$ to $0.6$ for the curated graph and $-1.9$ to $0.8$ for the extracted graph. The other three outcomes were absent.

\begin{figure}[t]
\centering
\includegraphics[width=\textwidth]{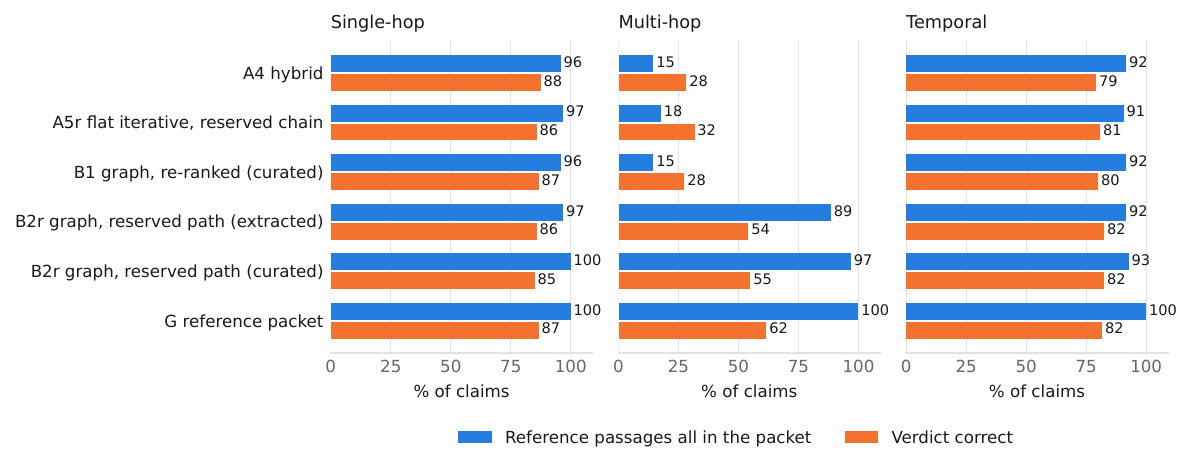}
\caption{Complete recovery of the reference passages and verdict accuracy for six arms at 1,000 passages, by stratum. The arms differ only on multi-hop claims, and there only the arms that reserve a graph path approach the reference packet. Numbers are those of Table~\ref{tab:main1k}.}
\label{fig:strata}
\end{figure}

Figure~\ref{fig:strata} shows the main comparison at 1,000 passages. Tables~\ref{tab:main1k} and~\ref{tab:main10k} give complete recovery and accuracy per arm and stratum, Table~\ref{tab:selected} in Appendix~\ref{app:tables} the full paired comparisons, and Table~\ref{tab:labels} accuracy by label.

\subsection{RQ1: flat against graph}

At 1,000 passages the retrieval arms in Table~\ref{tab:main1k} recover 95.8\% to 100\% of single-hop reference passages. Where verdicts were measured with evidence, accuracy ranges from 85.0\% to 87.5\%.

On multi-hop claims one-pass flat search fails, as the construction of the stratum makes likely. The re-ranked hybrid arm A4 puts the complete chain in the packet for 14.6\% of claims at 1,000 passages and for 4.2\% at 10,000, and its accuracy is 28.3\% and 22.5\%. With a reserved path recovery is 96.9\% and 90.6\% with the curated graph and 88.5\% with the extracted graph at 1,000 passages; accuracy is 55.0\% and 60.8\% with the curated graph and 54.2\% with the extracted one, against 61.7\% and 62.5\% with the reference packet.

On temporal claims flat search already recovers the valid passage for 92\% of claims at 1,000 passages, and the accuracy differences between the graph arms and hybrid retrieval are small.

Over all claims at 1,000 passages accuracy is 65.0\% for the hybrid arm, 74.2\% with a reserved path for either graph, and 76.7\% for the reference packet.

\subsection{RQ2: nomination against selection}

\begin{table}[htbp]
\centering\small
\caption{Effect of reserving a chain from the same candidates at 1,000 passages. Each comparison uses the same 96 multi-hop claims with reference evidence. The last column counts claims improved and worsened by reservation.}
\label{tab:reservation}
\begin{tabular}{@{}lrrr@{}}
\toprule
Source of candidates & Recovery gain (points) & 95\% interval & Improved / worsened \\
\midrule
Flat iterative search & 3.1 & 0.0 to 7.3 & 3 / 0 \\
Extracted graph & 74.0 & 64.6 to 82.3 & 71 / 0 \\
Curated graph & 82.3 & 74.0 to 89.6 & 79 / 0 \\
\bottomrule
\end{tabular}
\end{table}

Graph nomination improved the pool without improving complete multi-hop recovery in the packet at 1,000 passages. In arm B1 with the curated graph the pool holds every reference passage of every claim, yet after re-ranking against the claim the packet holds the complete chain for 14.6\% of multi-hop claims, the same as flat search; over all strata a third of the claims lose a reference passage between pool and packet. Reserving the slots of the best path raises multi-hop recovery by 82.3 points with the curated graph and by 74.0 points with the extracted graph, and accuracy over all claims by 9.4 and 8.9 points. The eviction described in the introduction is therefore real in this setting and explains the observed recovery gain when the nominated pool is held fixed.

Reservation improved complete recovery on 71 claims with the extracted graph and on three with iterative flat search (Table~\ref{tab:reservation}). The flat search still misses most chains (Table~\ref{tab:flat}). Without a model in the loop the flat iterative arm with a reserved chain recovers the complete chain for 17.7\% of multi-hop claims. With the 9B model picking the next passage it reaches 33.3\%, with the model writing the follow-up queries 25.0\%, and with bridge-conditioned scoring (A8r) 34.4\%. The model helps, at two to four further calls per claim, and all of these arms stay far below the extracted graph's 88.5\%. Over all claims the arm that ranks given the bridge passage is 5.8 points more accurate than the hybrid arm (70.8\% against 65.0\%; better on 26 claims, worse on 5), the arm in which the model picks is 3.9 points more accurate, and the arm in which it writes the queries is level with it. The first of these was added to the run after the others, with nothing adjusted. Both parts are needed: a nomination that follows the named roles, and a packet rule that keeps what was nominated.

Reservation has a cost on claims that cannot be decided. Of 24 multi-hop claims without enough information the hybrid arm judges 21 correctly and the graph arms 15 to 17: a reserved path that cannot be complete is sometimes read by the judge as evidence against the claim. The hybrid arm's 21 are not a merit of its packets, however. With them the judge calls most multi-hop claims undecidable, the supported and refuted ones included (Table~\ref{tab:labels}).

\subsection{RQ3: distractor density}

From 1,000 to 10,000 passages complete recovery of the hybrid arm falls from 67.4\% to 61.1\% and its accuracy from 65.0\% to 61.7\%. The curated graph with a reserved path keeps its recovery (96.5\% and 93.1\% over all claims; 96.9\% and 90.6\% on multi-hop claims) and its accuracy does not fall (74.2\% and 78.1\%), so its advantage over the hybrid arm grows. At the larger size the re-ranker lowers the hybrid arm's accuracy against the plain fusion order by 5.6 points (interval $-9.4$ to $-1.7$); at 1,000 passages the difference is $-2.2$ points with an interval that includes zero.

The extracted graph also loses complete chains as the corpus grows. For each larger corpus we reused the first 1,000 extractions and processed the 9,000 additional passages with the same frozen prompt and rules. With a reserved path the extracted graph recovers the complete chain for 88.5\% of multi-hop claims at 1,000 passages and for 81.2\% at 10,000, which is nine tenths of the curated graph's recovery at both sizes, and its accuracy over all claims is 74.2\% and 75.6\%. With guarded pruning it is 13.6 points more accurate than the hybrid arm at 10,000 passages (interval 9.2 to 18.1), where it was 8.6 points above at 1,000. Its nominations, when only re-ranked, leave the complete chain in the packet for 4.2\% of multi-hop claims, exactly as the hybrid arm does.

\begin{figure}[htbp]
\centering
\includegraphics[width=.82\linewidth]{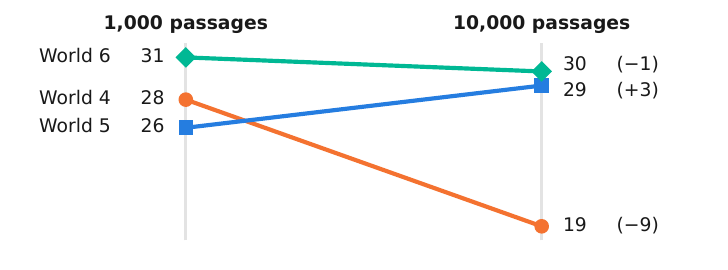}
\caption{Complete chains out of 32 per world with the extracted graph and reservation (B2r). Each line follows the same claims as the corpus grows. Parentheses give the change in the number recovered.}
\label{fig:worlds}
\end{figure}

Figure~\ref{fig:worlds} shows that world 4 accounts for nine of the ten losses. Across the three worlds, ten claims lost complete evidence and three gained it, a change of $-7.3$ points (95\% interval $-14.6$ to $0.0$). Omitting worlds 4, 5 and 6 in turn gives changes of $+3.1$, $-15.6$ and $-9.4$ points. With only three worlds, even the direction depends on which worlds are included.

\paragraph{Why did world 4 lose nine chains?}
All nine complete sets remained in the larger pool. In each case the graph reserved a single passage. For five three-hop claims the reference path ranked third, and for three two-hop claims it ranked second. Holding the extracted graph and all other weights fixed, reducing the per-hop penalty from the development choice of 0.5 to 0.2 moved all eight paths to first place. For the ninth claim the extractor had labelled the city--region link as \textit{other} at both sizes. The smaller packet had included the missing link through its remaining slots.

Across all 32 claims in world 4, penalties of 0.05, 0.2 and 0.5 put the complete reference set on the top path in 26, 27 and 19 cases respectively. The corresponding counts were 27, 29 and 20 in world 5 and 27, 30 and 24 in world 6. These are exploratory path counts. The reported packet scores retain the development-selected weights in Table~\ref{tab:weights}.

\subsection{RQ4: curated against extracted}

The extractor returned a usable answer for all 3,000 passages and restated the whole observation, with both names and the years, for 97.1 to 97.5\% of them. Extraction took 23 minutes per 1,000 passages.

The extracted graph comes close to the curated one. Multi-hop recovery with a reserved path is 88.5\% against 96.9\% (difference $-8.3$ points, 95\% interval $[-15.6,-2.1]$); in the three worlds the complete chain is in the packet for 28, 26 and 31 of 32 multi-hop claims with the extracted graph and for 31, 32 and 30 with the curated one. Accuracy over all claims is the same for both, 74.2\%. At 10,000 passages the picture is the same: the extractor restated the whole observation for 97.9 to 98.5\% of the passages, with one call in 30,000 that gave no usable answer; multi-hop recovery is 81.2\% against 90.6\% (difference $-9.4$ points, 95\% interval $[-16.7,-2.1]$), and accuracy over all claims with guarded pruning is 75.3\% against 76.7\% (difference $-1.4$ points, interval $-4.2$ to 1.4). The additional 9,000 passages took about 3.5 hours per world. Including the original calls gives about 3.9 hours of model time for a complete build.

Perfect correction of flagged passages adds little on the confirmation worlds (Table~\ref{tab:curation}). About twelve passages in 1,000 are still flagged by the extractor. Entity records for all 615 entities of a corpus raise multi-hop recovery from 88.5\% to 91.7\%, the review of the flagged passages raises it to 89.6\%, and both together to 92.7\%, against 96.9\% for the curated graph.

\begin{table}[htbp]
\centering\small
\caption{Complete recovery (\%) of the graph arms on the extracted graph at 1,000 passages under simulated curation. Counts give entity records supplied and flagged passages corrected per world. B1 re-ranks the pool, B2 reserves the best path and prunes by time. Retrieval only. Upper block: worlds 4 to 6. Lower block: development worlds 1 to 3, extracted with the same prompt.}
\label{tab:curation}
\begin{tabularx}{\textwidth}{@{}Xrrrrrrrrrr@{}}
\toprule
 & Entity & Passages & \multicolumn{2}{c}{Single-hop} & \multicolumn{2}{c}{Multi-hop} & \multicolumn{2}{c}{Temporal} & \multicolumn{2}{c}{All} \\
Graph & records & reviewed & B1 & B2 & B1 & B2 & B1 & B2 & B1 & B2 \\
\midrule
Extracted & 0 & 0 & 95.8 & 96.9 & 14.6 & 88.5 & 91.7 & 100.0 & 67.4 & 95.1 \\
Extracted & 62 & 0 & 95.8 & 96.9 & 14.6 & 86.5 & 91.7 & 100.0 & 67.4 & 94.4 \\
Extracted & 153 & 0 & 95.8 & 97.9 & 14.6 & 88.5 & 91.7 & 100.0 & 67.4 & 95.5 \\
Extracted & 307 & 0 & 95.8 & 97.9 & 14.6 & 88.5 & 91.7 & 100.0 & 67.4 & 95.5 \\
Extracted & 615 & 0 & 95.8 & 99.0 & 14.6 & 91.7 & 91.7 & 100.0 & 67.4 & 96.9 \\
Extracted & 0 & 12 & 95.8 & 96.9 & 14.6 & 89.6 & 91.7 & 100.0 & 67.4 & 95.5 \\
Extracted & 615 & 12 & 95.8 & 99.0 & 14.6 & 92.7 & 91.7 & 100.0 & 67.4 & 97.2 \\
Curated graph & 615 & 1000 & 95.8 & 100.0 & 14.6 & 96.9 & 91.7 & 100.0 & 67.4 & 99.0 \\
\midrule
Extracted & 0 & 0 & 96.9 & 99.0 & 8.3 & 78.1 & 91.7 & 99.0 & 65.6 & 92.0 \\
Extracted & 61 & 0 & 96.9 & 99.0 & 8.3 & 80.2 & 91.7 & 99.0 & 65.6 & 92.7 \\
Extracted & 154 & 0 & 96.9 & 100.0 & 8.3 & 82.3 & 91.7 & 99.0 & 65.6 & 93.8 \\
Extracted & 308 & 0 & 96.9 & 100.0 & 8.3 & 83.3 & 91.7 & 100.0 & 65.6 & 94.4 \\
Extracted & 616 & 0 & 96.9 & 100.0 & 8.3 & 84.4 & 91.7 & 100.0 & 65.6 & 94.8 \\
Extracted & 0 & 15 & 96.9 & 99.0 & 8.3 & 86.5 & 91.7 & 99.0 & 65.6 & 94.8 \\
Extracted & 616 & 15 & 96.9 & 100.0 & 8.3 & 92.7 & 91.7 & 100.0 & 65.6 & 97.6 \\
Curated graph & 616 & 1000 & 96.9 & 100.0 & 8.3 & 94.8 & 91.7 & 100.0 & 65.6 & 98.3 \\
\bottomrule
\end{tabularx}
\end{table}

\paragraph{Sensitivity to claim wording.}
We repeated retrieval for the same 96 evidence-bearing multi-hop claims at 1,000 passages with three fixed rewrites. We replaced the founder and birth construction with \emph{The person who set up $X$ came into the world in $Y$}, the birthplace construction with \emph{$X$ came into the world in a city within $Y$}, and the head-office construction with \emph{$X$ has its main administrative offices in $Y$}. Names, reference passages, facts and development weights stayed fixed. These rewrites deliberately avoid the lexical cues of the path scorer.

Complete extracted-graph pools fell from 89 to 84 of 96. Complete packets with reservation fell from 85 to 55 (88.5\% to 57.3\%, a change of $-31.2$ points, 95\% interval $[-40.6,-21.9]$). Thirty claims lost complete evidence and none gained it. Independent re-ranking recovered seven chains and hybrid search six, down from 14 each. The graph retained an advantage, but selecting the right path was sensitive to the wording. Three deliberate substitutions cannot establish robustness to natural paraphrases.

\subsection{Pruning by valid time}

Pruning the observations whose period does not cover the claim's year completes recovery on temporal claims (100\%, against 92.7\% without pruning). Unguarded, it costs accuracy: of the 24 claims that name a year before the first recorded period, 16 are judged correctly without pruning and 6 with it (Table~\ref{tab:labels}). When no period covers the year, pruning removes every observation of the office, the best remaining path is an unrelated one, such as the person's birthplace and its region, and the judge reads that reserved path as refuting the claim. The absence of a record is information, and a pruned path cannot carry it.

The guard of arm B2g keeps the recovery and removes most of the loss: 13 of the 24 claims are judged correctly, and temporal accuracy is 5.8 points above unguarded pruning with either graph. The guard retained the improvement in temporal recovery. Its accuracy relative to unpruned retrieval remains uncertain.

\subsection{The judge, and what the graph can tell it}\label{sec:pathnote}

With the reference-packet control the judge is right on 76.7\% of claims at 1,000 passages and 77.2\% at 10,000. Of 144 refuted claims it calls 36 undecidable, of 144 supported claims it calls 22 refuted and 10 undecidable, and of 72 undecidable claims it calls 14 refuted. On multi-hop claims it reaches 61.7\% with complete evidence. For claims without enough information G uses the hybrid packet because there are no reference passages. The gap between G and the reserved graphs is under three points overall. Even with complete reference evidence the judge makes errors, and this comparison cannot attribute every remaining error to a single stage.

\begin{figure}[t]
\centering
\includegraphics[width=0.82\textwidth]{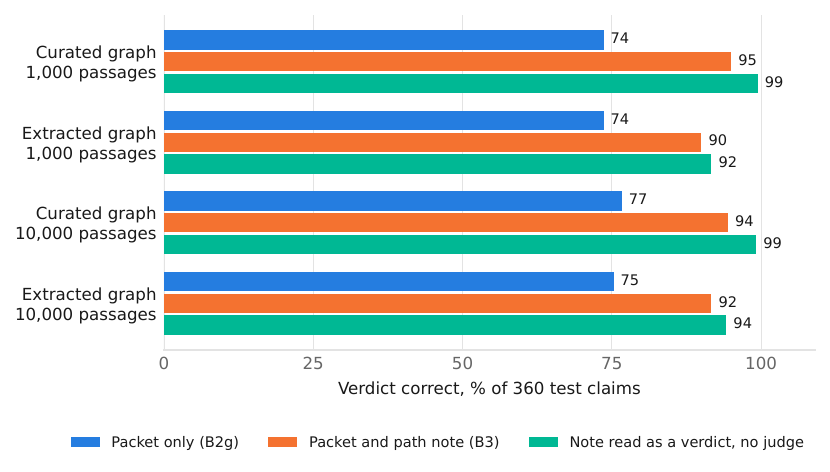}
\caption{Verdict accuracy over all test claims with the B2g packet, with the packet and the note, and of the note read as a verdict without the judge. Numbers are those of Table~\ref{tab:pathnote}.}
\label{fig:pathnote}
\end{figure}

Arm B3 gives the judge the B2g packet and the one-line note read from the graph (Table~\ref{tab:pathnote}, Figure~\ref{fig:pathnote}).

With the note, accuracy over all claims rises from 73.6\% to 90.0\% with the extracted graph (interval of the difference 12.2 to 20.6 points), from 73.6\% to 95.0\% with the curated graph, and at 10,000 passages from 75.3\% to 91.7\% with the extracted graph (interval 12.5 to 20.6 points) and from 76.7\% to 94.4\% with the curated one. The note does not mislead on claims without a record: of the 72 claims without enough information the judge is right on 72 with the note and the extracted graph, and on 52 without it.

The note alone is right for 91.7\% of claims with the extracted graph, more than the judge with the note (90.0\%) and far more than the judge with the reference passages and no note (76.7\%). On the curated graph it is right for 99.4\%, which only says that the claims were generated from that graph. What the result shows is therefore not that a note helps a judge, but that on this corpus a direct reading of the extracted graph decides better than the 9B judge reads passages, and that the judge mostly follows it. This holds for a corpus whose claims follow ten forms and whose relations the reading knows by their cue words. Whether any of it carries over to real text is open, and on HoVer no such reading is available, because neither HoVer graph implements this cue-based reading (Section~\ref{sec:hover}).

\subsection{Larger judges on the same packets}

Whether a better packet changes the verdict depends on whether the judge can use it. The packets of this run at 1,000 passages were therefore judged again, with the prompt and all settings unchanged, by two further models, Qwen~3.8 27B and Qwen~4 (Table~\ref{tab:models}; results in Table~\ref{tab:rejudge}). Neither answers anything but \textit{not enough information} without passages.

With the 27B judge the gain from the graph is larger. On multi-hop claims accuracy with the reference packet rises from 61.7\% to 80.0\%, with the curated graph from 55.0\% to 80.0\% and with the extracted graph from 54.2\% to 73.3\%, while the hybrid arm rises from 28.3\% to 35.8\%. Over all claims the extracted graph is 13.6 points above the hybrid arm (interval 9.4 to 17.8), where it was 8.6 points above with the 9B judge, and the curated graph is 15.8 points above. The difference between the two graphs, which the 9B judge did not show, becomes visible: the extracted graph is 2.2 points below the curated one over all claims (interval $-4.2$ to $-0.6$) and 6.7 points below on multi-hop claims. The curated graph is level with the reference packet. Qwen~4 gives the same order of the arms with lower accuracies, 74.7\% for the extracted graph and 62.2\% for the hybrid arm.

The larger judges err differently. With reference packets the 27B judge calls 4 of 144 refuted claims undecidable, where the 9B judge calls 36 so, and calls 38 of 72 undecidable claims refuted, where the 9B judge calls 14 so. Qwen~4 resembles the 9B judge in this. The prompt was written for the 9B judge and was not adapted.

Both larger models can reason before they answer, and all calls so far switched that off, as for the 9B judge. The same packets were therefore judged once more by both with reasoning on and nothing else changed but the limit on the length of the answer (Table~\ref{tab:rejudge-think}). Both models gained accuracy under the reasoning setting. With the reference packet the 27B judge is right for 96.4\% of all claims, where it was right for 81.7\%, and Qwen~4 for 96.1\%, where it was right for 76.1\%. Two frequent errors become rarer. With reference packets the 27B judge now calls 2 of 72 undecidable claims refuted, where it called 38 so, and Qwen~4 calls 3 of 144 refuted claims undecidable, where it called 36 so.

\begin{table}[htbp]
\centering\small
\caption{The stored packets at 1,000 passages judged by the two larger models without and with reasoning (+r): verdict accuracy (\%).}
\label{tab:rejudge-think}
\begin{tabularx}{\textwidth}{@{}Xrrrrrrrr@{}}
\toprule
 & \multicolumn{4}{c}{Multi-hop} & \multicolumn{4}{c}{All} \\
Arm & 27B & 27B+r & Q4 & Q4+r & 27B & 27B+r & Q4 & Q4+r \\
\midrule
A4 hybrid & 35.8 & 39.2 & 30.8 & 36.7 & 66.4 & 75.8 & 62.2 & 74.4 \\
B1 extracted graph, re-ranked & 35.0 & 40.0 & 31.7 & 35.8 & 66.7 & 76.1 & 62.8 & 73.3 \\
B2g extracted graph, reserved path & 73.3 & 88.3 & 66.7 & 90.0 & 80.0 & 94.4 & 74.7 & 93.6 \\
B2g curated graph, reserved path & 80.0 & 91.7 & 73.3 & 94.2 & 82.2 & 96.1 & 76.7 & 94.7 \\
G reference packet & 80.0 & 93.3 & 71.7 & 95.8 & 81.7 & 96.4 & 76.1 & 96.1 \\
C claim only & 20.0 & 20.0 & 20.0 & 20.0 & 20.0 & 20.0 & 20.0 & 20.0 \\
\bottomrule
\end{tabularx}
\end{table}

The difference between packets is larger with these judge settings. On multi-hop claims the hybrid arm stays at 39.2\% with the 27B judge and 36.7\% with Qwen~4, because the chain is not in its packet, while the extracted graph with a reserved path gives 88.3\% and 90.0\%. Over all claims the extracted graph is 18.6 points above the hybrid arm with the 27B judge (interval 14.7 to 22.8) and 19.2 points with Qwen~4 (interval 14.7 to 23.6); for the 27B judge, subtracting the curated and reference accuracies from the extracted graph accuracy gives $-1.7$ points ($-3.3$ to $0.0$) and $-1.9$ points ($-3.9$ to $-0.3$), respectively. The result also places the path note of Section~\ref{sec:pathnote}. The note raised the 9B judge to 90.0\% with the extracted graph, and the reading of the graph alone was right for 91.7\%; a judge that reasons reaches 94.4\% from the same passages with no note. The stronger configuration reached this accuracy without the cue-based rule. Reasoning has a price: the 27B judge took 13.5 seconds per call where it took 1.6, and Qwen~4 took 3.0 where it took 0.8. One call of each model gave no usable answer and counts as wrong.

\section{The development run and what it changed}\label{sec:development}

In worlds 1--3, independent re-ranking recovered complete multi-hop evidence for 8.3\% of claims from the curated graph pool and 7.3\% from hybrid search. Reserving the curated path recovered 94.8\% (Table~\ref{tab:dev1k}). The model that picked each next flat passage reached 25.0\%. These results motivated testing additional flat searches on fresh worlds.

With the original extractor, reservation recovered 61.5\%. Correcting the flagged passages raised this to 85.4\%, compared with 67.7\% after supplying all entity records. Of 157 flagged passages, 82 used unfamiliar location phrasing, 36 described a head office as a main seat, and 38 answers were truncated. Widening two relation descriptions and raising the output limit brought recovery to 78.1\% without manual correction (Table~\ref{tab:curation}). In a separate check on world 1 alone, increasing the corpus from 1,000 to 10,000 passages with the original prompt reduced recovery from 78.1\% to 59.4\% on 32 chains.

Unguarded pruning cut correct judgements on uncovered years from 19 to seven of 24, prompting the guard. On 24 single-hop claims without a record, a note based on the highest-scoring path reduced correct judgements from 23 to 11. Excluding backward steps helped only partly. The final rule requires a direct path from the entity in question. These changes preceded confirmation.

\section{A check on Wikipedia text: HoVer}\label{sec:hover}

The findings so far come from generated text. To see whether the two that concern selection hold on real text, the flat arms and a graph with a reserved chain were run on HoVer claims \cite{jiang2020}, which need two to four Wikipedia paragraphs. The store has 3,479 paragraphs. Of 410 claims whose supporting pages are all in the store, 350 are test claims; nothing was tuned. There is no curated graph here. The Qwen~3.5 9B model listed the named entities of each paragraph (one call failed), a paragraph became one observation node over those names and its page title, and names were compared after lower-casing, tokenisation and removal of trailing parenthetical qualifiers: 19,722 entities, 2,874 of them in more than one paragraph. A chain of up to four linked paragraphs was chosen by the share of the claim's names it covers. The verdict has two values, so a judge without passages is right for half of the claims.

\begin{table}[htbp]
\centering\small
\caption{HoVer, 350 test claims (130, 116 and 104 with two, three and four supporting pages). Complete recovery (R) and verdict accuracy (A) in \%; pool recall over all claims.}
\label{tab:hover}
\begin{tabularx}{\textwidth}{@{}Xrrrrrrrrr@{}}
\toprule
 & \multicolumn{2}{c}{2 pages} & \multicolumn{2}{c}{3 pages} & \multicolumn{2}{c}{4 pages} & \multicolumn{2}{c}{All} & Pool \\
Arm & R & A & R & A & R & A & R & A & recall \\
\midrule
A4n hybrid, no re-ranker & 93.8 & 60.8 & 44.8 & 61.2 & 20.2 & 60.6 & 55.7 & 60.9 & 76.6 \\
A4 hybrid & 86.2 & 68.5 & 44.8 & 56.0 & 10.6 & 59.6 & 50.0 & 61.7 & 76.6 \\
A5 iterative flat, re-ranked & 86.2 & 68.5 & 44.8 & 56.0 & 13.5 & 61.5 & 50.9 & 62.3 & 82.6 \\
A5r iterative flat, reserved chain & 86.9 & 64.6 & 50.9 & 60.3 & 14.4 & 62.5 & 53.4 & 62.6 & 82.6 \\
B1 graph, re-ranked & 86.2 & 67.7 & 46.6 & 54.3 & 11.5 & 59.6 & 50.9 & 60.9 & 87.1 \\
B2r graph, reserved chain & 89.2 & 63.8 & 56.9 & 54.3 & 28.8 & 66.3 & 60.6 & 61.4 & 87.1 \\
G reference packet & 100.0 & 69.2 & 100.0 & 68.1 & 100.0 & 64.4 & 100.0 & 67.4 & 100.0 \\
C claim only & 0.0 & 50.0 & 0.0 & 50.0 & 0.0 & 52.9 & 0.0 & 50.9 & 0.0 \\
\bottomrule
\end{tabularx}
\end{table}

Table~\ref{tab:hover} repeats the first finding. Adding the graph's chains to the pool raises pool recall from 76.6\% to 87.1\%, and after re-ranking against the claim the packet is no better than the hybrid arm's (complete recovery 50.9\% against 50.0\%). Reserving the best chain raises recovery to 60.6\%, by 9.7 points over the re-ranked graph arm (interval 6.6 to 13.1), and the gain grows with the number of pages: 3.1, 10.3 and 17.3 points. The gain is far smaller than on the generated corpus, where the graph was built from typed relations. On HoVer the graph matches normalised names without resolving aliases and chooses the chain by name coverage alone. Reserving the chain of the flat iterative search adds 3.4 points over the hybrid arm.

The 9B verdict accuracies were close. Accuracy is 61.7\% for the hybrid arm, 61.4\% with the reserved chain (difference $-0.3$, interval $-4.3$ to $3.7$) and 67.4\% with the reference paragraphs, against 50.9\% with no passages. With every supporting paragraph in hand the 9B judge gains 5.7 points over hybrid retrieval, so there is little for retrieval to win on this task with this judge, and ten points of recovery do not show in it. On real text, too, the re-ranker lowers the hybrid arm's recovery against the plain fusion order, by 5.7 points.

\subsection{Claims that need three or four pages}

A second HoVer run takes only claims that need three or four pages, and adds the flat arm that ranks later passages given the bridge passage, with three steps. The store contains 3,551 paragraphs, one per page, drawn from the context paragraphs of the underlying HotpotQA questions and the introductions of supporting pages in the FEVER Wikipedia dump. All supporting pages had to be present. Of 440 eligible claims sampled, 400 were test claims, 200 for each number of pages. The two test cohorts share 36 claims. We reused the first name-graph method without tuning.

Table~\ref{tab:hover-deep} in Appendix~\ref{app:tables} separates three-page and four-page claims. Re-ranking the graph pool gives a small observed change (complete recovery 40.5\% against 39.8\% for the hybrid arm, with pool recall raised from 66.8\% to 84.0\%). Reserving the chain adds 8.8 points (interval 5.5 to 12.0), more for four pages (12.0) than for three (5.5). The 9B verdict accuracies again differ little.

Model-guided flat search recovered 72.2\% overall, 89.5\% for three pages and 55.0\% for four. It exceeded hybrid retrieval by 32.5 points and the reserved name graph by 23.0 points (interval 18.2 to 28.0). The ordering on the generated corpus was reversed. There the graph could follow typed roles matched to claim templates. Here the graph groups paragraphs by shared normalised names and scores chains by name coverage. The model can generate new search terms after reading a bridge. Neither HoVer graph resolves aliases across pages.

The accuracy advantage is small and uncertain with the 9B judge. Accuracy is 61.5\% for the hybrid arm, 61.3\% with the reserved chain, 63.7\% for the flat arm with the model in the loop and 64.5\% with the reference paragraphs, against 50.0\% with no passages. With every supporting paragraph in hand the judge gains three points over hybrid retrieval, and 32 points more recovery buy 2.2 points of accuracy with an interval that includes zero.

\paragraph{What does reservation add to model-guided search?}
The name graph and model-guided search put complete evidence in 336 and 334 of 400 pools respectively. Their reserved packets contained 197 and 289 complete sets. These marginal totals can describe different claims. To isolate selection we returned to the 40 recorded candidates of model-guided search for each claim. We ranked all 40 against the claim with the original cross-encoder. A8 takes the first eight. A8r keeps the saved chain first and fills the remaining slots in the same ranking order.

A8 recovered 161 complete sets (40.2\%) and A8r recovered 289 (72.2\%). Reservation gained 129 and lost one, a paired gain of 32.0 points (95\% interval 27.5 to 36.8). Thus the model-guided nominations alone left recovery close to the hybrid arm's 159 complete sets. Protecting the chosen chain accounted for most of the difference.

The original A8r implementation filled spare slots from the ranked first pass. In one of 400 packets this included a non-reference passage outside the recorded final pool. Restricting selection to that pool changed this one packet and no recovery outcome. All verdict comparisons use the original packets actually judged.

\paragraph{Additional Wikipedia distractors.}
We added the 2,532 titles unique to the earlier store, keeping the deeper store's paragraph for each shared title. We reused the saved embeddings and lists of names and rebuilt the links. On the same 400 claims, increasing the store from 3,551 to 6,083 paragraphs reduced complete packets from 159 to 142 for hybrid search, 162 to 146 for the re-ranked graph and 197 to 185 with reservation. The graph still nominated complete evidence for 335 claims. With reservation four claims gained complete evidence and 16 lost it ($-3.0$ points, interval $-5.3$ to $-0.8$). This comparison covers hybrid and name-graph retrieval only.

\subsection{A graph of statements on real text}

The generated corpus gives the graph an inventory of relations that matches the claim templates. To test a graph of statements on Wikipedia, the Qwen~3.5 9B model read every paragraph of the same store again and listed its statements as subject, relation phrase and object: 32,990 statements over 29,231 names, 9,563 of them in more than one statement, with no failed call in 3,551. A statement is an observation node over its two names and the title of its page. A chain of statements that share a name is scored by how close its wording is to the claim, by the share of the claim's names it touches and by its length; the paragraphs of the best chain are reserved (arm B2t) or only added to the pool (B1t). The prompt and the weights were fixed after one check on 40 development claims, which led to the page title being added as a participant. Only retrieval is measured.

\begin{figure}[htbp]
\centering
\includegraphics[width=\linewidth]{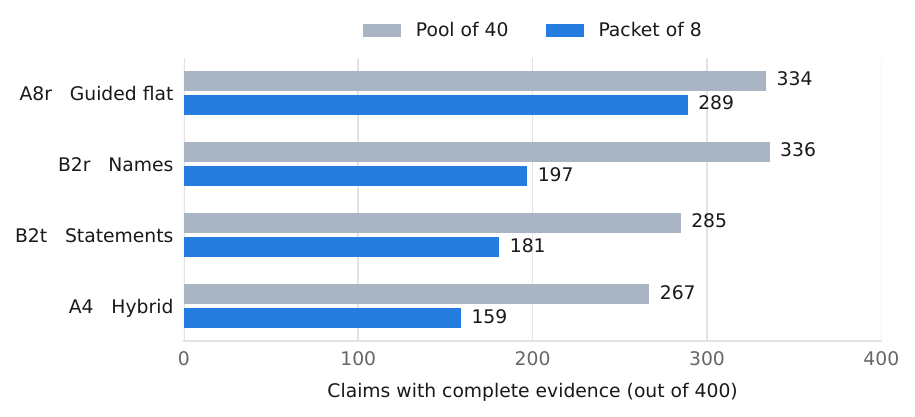}
\caption{Complete reference sets before and after selection on 400 HoVer claims. Both graphs and guided flat search reserve a chain. Hybrid search takes the eight highest MiniLM scores. Tables~\ref{tab:hover-deep} and~\ref{tab:hover-typed} split the results by page count.}
\label{fig:hover-selection}
\end{figure}

Figure~\ref{fig:hover-selection} shows where the methods lose evidence. The graph of statements starts with fewer complete pools than the graph of names. With a reserved chain it puts all supporting pages in the packet for 45.2\% of the claims, 5.5 points above the hybrid arm, 4.0 points below the graph of names (interval $-7.5$ to $-0.8$) and 27.0 points below the flat arm with the model in the loop. After independent re-ranking its recovery equals that of hybrid search. Its pool holds the supporting pages for 71.2\% of the claims, where the graph of names reaches 84.0\%: the statements connect fewer of the right paragraphs. On the development claims the supporting paragraphs were linked through shared names for 17 of 40 claims with statements and for 22 with the names of the paragraphs. The model writes the same entity in different forms from one paragraph to the next, and a statement carries two names where a paragraph carries eight. These disconnected chains identify missed name matches as one possible source of lost pages. The two graphs also differ in participants per observation and in chain scoring. Measuring the effect of entity linking would require varying the linker within one graph and scoring rule.

\subsection{Larger judges on the HoVer packets}

The packets of the run on claims that need three or four pages were judged again by the same two larger models (Table~\ref{tab:rejudge-hover}). With no passages both are right for half of the claims, as the 9B judge is.

With the 27B judge the reference paragraphs give 74.8\% where the 9B judge reached 64.5\%, and the gain in recovery now reaches the verdict. The flat arm with the model in the loop is 9.8 points above the hybrid arm (72.8\% against 63.0\%; interval 5.8 to 13.8) and within 2.0 points of the reference paragraphs; the graph of names with a reserved chain is 4.0 points above the hybrid arm (interval 0.2 to 7.8). With the 9B judge the first of these differences was 2.2 points with an interval that included zero. Qwen~4 gives 67.8\%, 63.0\% and 61.5\% for the three arms and 71.5\% for the reference paragraphs. On these HoVer claims the accuracy advantage of model-guided flat search over hybrid search was detectable with the 27B judge. On generated multi-hop claims the 9B judge already showed a substantial graph advantage.

\begin{figure}[htbp]
\centering
\includegraphics[width=.9\linewidth]{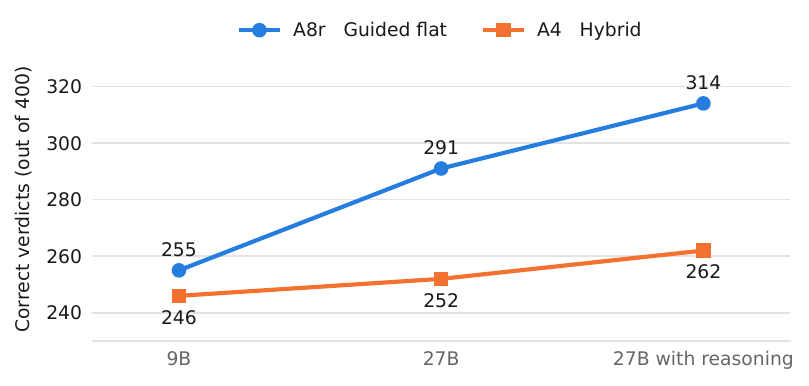}
\caption{Correct verdicts on the same 400 HoVer claims. The last setting enables reasoning and increases the answer budget. Tables~\ref{tab:rejudge-think-hover} and~\ref{tab:hover-by-label} include the other arms and the breakdown by label.}
\label{fig:hover-judges}
\end{figure}

Figure~\ref{fig:hover-judges} compares two retrieval methods on the same claims. Each judge read the same stored packets for a given arm. Guided search produced nine more correct verdicts than hybrid search with the 9B judge, 39 more with the 27B judge and 52 more with the reasoning 27B judge.

With reasoning the overall accuracy of Qwen~4 is within 2.3 points of the 27B judge in every row, at 5.3 seconds per call against 18.6; the observed gap narrows when reasoning and the answer budget change together. Eight of its 2,007 calls gave no usable answer and count as wrong. Reasoning raises every arm that has passages, and raises the arms with better packets more. With the 27B judge the reference paragraphs give 82.5\%, the flat arm with the model in the loop 78.5\%, the graph of names with a reserved chain 70.0\% and the hybrid arm 65.5\%. The flat arm with the model in the loop is 13.0 points above the hybrid arm (interval 9.2 to 16.8) and 8.5 points above the graph of names (interval 5.0 to 12.0); the graph of names is 4.5 points above the hybrid arm (interval 1.5 to 7.5). The reference paragraphs are 4.0 points above the flat arm with the model in the loop (interval 1.0 to 7.0), nearly all of it on claims that need four pages, where that arm recovers the complete set for 55.0\% of the claims. Qwen~4 gives the same order and differences of the same size. The reserved graph and hybrid arm were nearly tied with the 9B judge (61.3\% and 61.5\%). With the reasoning 27B judge the graph led by 4.5 points. Across these HoVer settings the clearest change was the size of the advantage for model-guided flat search.

\paragraph{Which verdicts change?}
Table~\ref{tab:hover-by-label} separates the two labels. The binary prompt asks the judge to answer \emph{not supported} when evidence is missing. With the reasoning 27B judge, model-guided search gave 53 more correct decisions on supported claims than hybrid retrieval and one fewer on unsupported claims. With the 9B judge the corresponding changes were $+16$ and $-7$.

For each claim we subtracted the correctness indicator of A4 from that of A8r for each judge and compared these differences across judges. The advantage increased by 10.8 points from 9B to reasoning 27B (95\% interval 5.8 to 16.0). Within the 27B model, enabling reasoning and increasing the answer budget changed the advantage by 3.2 points ($-0.2$ to $6.8$). The latter interval includes zero. The first comparison changes both the model and the inference settings. Contrasts are calculated before rounding.

\subsection{How much depends on the re-ranker?}\label{sec:bge}

We repeated final selection with \href{https://huggingface.co/BAAI/bge-reranker-v2-m3}{BGE-reranker-v2-m3} (revision \texttt{953dc6f6}). We kept the original forty candidates, upstream search decisions and reserved passage identifiers. We scored each claim and passage together in single precision, truncating the pair at 512 tokens, and sorted by decreasing logit with passage identifier breaking ties. We neither tuned the model nor obtained new verdicts.

\begin{figure}[htbp]
\centering
\includegraphics[width=\linewidth]{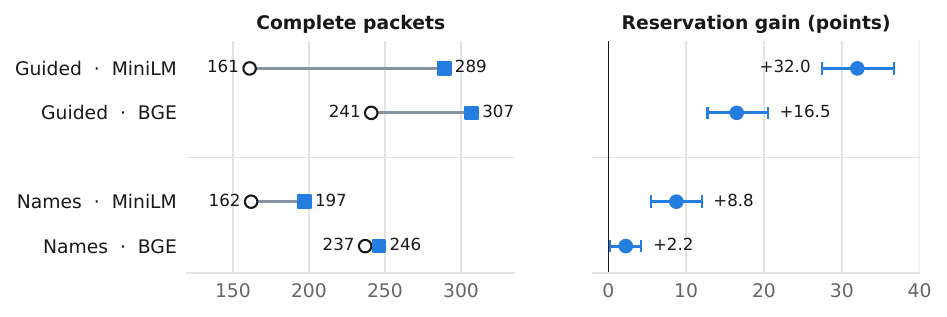}
\caption{Final selection from fixed pools on 400 HoVer claims. Circles on the left show independent ranking and squares show reservation. The right panel gives paired gains in percentage points with 95\% bootstrap intervals. Guided search compares A8 with A8r and the name graph compares B1 with B2r. Table~\ref{tab:bge} also reports the generated cohort.}
\label{fig:hover-rerank}
\end{figure}

On HoVer (Figure~\ref{fig:hover-rerank}), BGE reduced the number of complete guided pools that lost evidence under independent ranking from 173 to 93. Reservation then gained 69 sets and lost three, a net gain of 16.5 points (paired 95\% interval 12.8 to 20.5), compared with 32.0 points for MiniLM. For the name graph the BGE gain was only nine sets, or 2.2 points (0.2 to 4.2). On generated text at 1,000 passages the extracted graph still gained 61 chains out of 96 with BGE (63.5 points, 54.2 to 72.9). Thus MiniLM amplified the observed cost of ranking each passage independently. The size of the remaining gain depends on which path the search can reserve.

\subsection{When does the graph repay its indexing cost?}\label{sec:cost}

\begin{figure}[htbp]
\centering
\includegraphics[width=\linewidth]{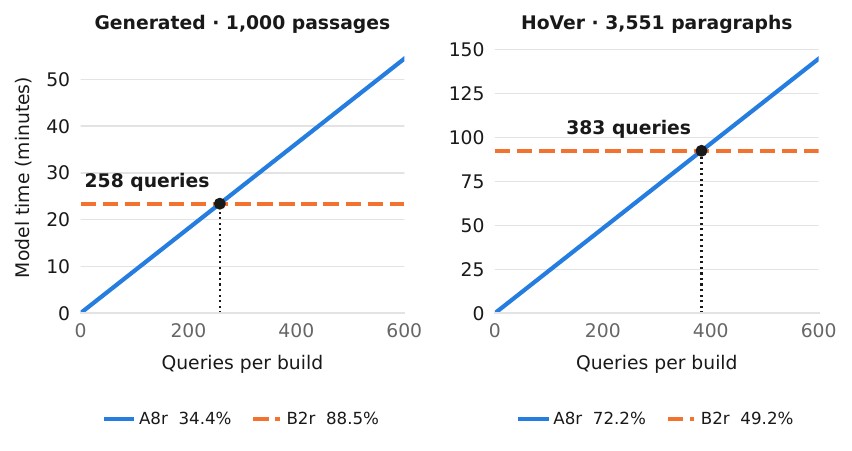}
\caption{Cumulative retrieval model time between complete index builds, projected from measured call durations. The dashed line shows graph extraction (B2r) and the solid line shows guided flat search (A8r). Percentages give complete multi-hop recovery with MiniLM. The panels use different time scales.}
\label{fig:cost}
\end{figure}

Let $I$ be the time spent extracting the graph once and $q$ the mean model time for one model-guided search. For $N$ queries between complete builds, the two methods use equal model time at $N=I/q$ (Figure~\ref{fig:cost}). On generated text the three builds took 4,214 seconds in total and 990 search calls took 1,959 seconds across 360 test claims. Using unrounded durations, the crossover is about 258 queries per world. Above that volume the graph used less model time at the observed rates and recovered more chains.

On HoVer, name extraction took 5,545 seconds for 3,551 paragraphs. The 2,556 search calls took 6,373 seconds across 40 development and 400 test claims. Above about 383 queries per build the graph saves model time, but the 23.0-point recovery deficit remains. A service that needs the extra complete sets may still prefer the query-time search.

Table~\ref{tab:cost} uses the observed query mix for timing and the 96 synthetic and 400 HoVer evidence-bearing multi-hop test claims for recovery. The estimates exclude embedding, cross-encoding, traversal, storage and judgement. They measure the language-model component of latency. Incremental updates or a different query mix would change the crossover.

\section{Limits}\label{sec:limits}

The generated passages state one fact each in clean prose, with a known relation inventory and ten claim forms. The curated graph supplies the facts from which the text was rendered. Even the extracted graph benefits from the match between the claim templates and the path scorer. Its sensitivity to wording and to development-set weights limits extrapolation to new domains.

On HoVer both graphs use normalised names without an alias resolver. Model-guided search can propose different surface forms after reading the evidence. The comparison changes access to that capability, the search procedure and the model-call budget together. It cannot establish how well a graph with entity linking would perform or how much of the observed gap is due to aliases.

The larger corpus has 10,000 passages. The accuracy loss that motivates the study appeared at twenty million. The synthetic comparison increases distractor density around the same entities. Both Wikipedia cohorts require all annotated pages to be present, and even the expanded store has only 6,083 paragraphs. These checks leave open how the methods perform in open-domain search.

The flat arms with the model in the loop use the same Qwen~3.5 9B model as the judge. A stronger model writing the queries or scoring the candidates, a full implementation of a published method such as IRCoT \cite{trivedi2023} or BridgeRAG \cite{bacellar2026}, and a set-level final ranking \cite{yun2026} may do better than our arms; what the arms show is the distance on this corpus with one small model. A late-interaction encoder was not available and the hybrid arm fuses two views, not three.

The path note of arm B3 is close to a verdict, and in its third version it is a direct reading of the graph by cue words fitted to the claim forms; it measures what the judge loses, and is not a method ready for use. The curation curve counts supplied records and corrected passages. Estimating the cost of editorial review would require measurements of human accuracy and time.

The main judge is one 9B model; two further models judged the stored packets of two runs again with a prompt written for the 9B judge. The 9B judge, the extractor and the model in the flat arms answered without reasoning; the two further judges were run without and with it, on the stored packets of the main arms at 1,000 passages and of the HoVer claims that need three or four pages only. The path note was not judged by them. The reference packet guarantees the presence of the annotated evidence. Its order and extra passages can still influence a verdict. Another packet can yield higher accuracy. Claims that turn on who said something, on negation, or on conflicting sources are not in this run.

\section{Conclusion}

A search can find every passage needed for a claim and still deliver an incomplete chain to the judge. On generated text, reserving the best path from the extracted graph recovered 71 additional chains out of 96 without losing any. The method relied on recognising the claim's relations. Removing familiar cues reduced recovery from 85 to 55 chains. At 10,000 passages the loss was concentrated in one world, where a strong length penalty favoured a single passage over eight complete paths.

On HoVer, the name graph and model-guided search found complete evidence in almost the same number of pools. Selection separated the methods. With the candidates of model-guided search held fixed, independent MiniLM ranking recovered 161 complete sets and reservation recovered 289. The reserved name graph recovered 197 and the statement graph 181. With BGE, guided search recovered 241 sets under independent ranking and 307 with reservation. The name graph gained only nine sets with reservation under BGE. Neither graph resolved aliases, so this comparison leaves open what entity linking could add.

For the generated worlds the extracted graph combined higher recovery with lower cumulative retrieval model time beyond about 258 queries per build. On HoVer the name graph saved model time beyond about 383 queries but recovered 92 fewer complete sets in 400 claims. In this setting the value of the additional evidence depends partly on the judge. With a reasoning 27B judge, model-guided retrieval gained 53 correct supported verdicts over hybrid search and lost one correct unsupported verdict. With the 9B judge the corresponding changes were 16 and seven. Measuring the pool, the packet and the verdict separately shows where a bridge was lost and how much the judge gained when it reached the packet.

\appendix
\section{How a flat search reaches pages the claim does not name}\label{app:flat}

The flat search (A8r) uses no graph. It starts with the highest-ranked passage and asks a model for names and queries suggested by the evidence so far. The model then scores the resulting candidates in context. The best candidate joins the evidence for the next step. A name absent from the claim can therefore become a search term. Each complete step uses two model calls.

We illustrate the search with three examples from the HoVer run in Section~\ref{sec:hover}. We considered three-page test claims shorter than 220 characters in run order. The first two examples are the first cases with at least two additions where A8r recovered every required page and hybrid search missed at least one. The third is the first incomplete A8r case with at least one addition. The examples were selected by outcome. The tables identify each claim by the first eight characters of its ID and give page titles and proposals from the call record.

\paragraph{Example 1 (all pages found).}
HoVer ID 16a727aa (not supported).

\noindent Pages needed: \textit{Hallam Foe (novel)}; \textit{Jamie Bell}; \textit{Jumper (2008 film)}. The hybrid search puts 1 of them in its packet: \textit{Jumper (2008 film)}.

\begin{center}\small\begin{tabularx}{\textwidth}{@{}lXX@{}}\toprule
Step & Most recent page and proposed searches & Page added \\ \midrule
1 & \textit{Jumper (2008 film)} \newline Proposed: Hayden Christensen; Hallam Foe; Did Hayden Christensen star in a film adaptation of Hallam Foe?; Who starred in the 2014 film adaptation of Hallam Foe?; Is there a film adaptation of the novel Hallam Foe? & \textit{Hallam Foe (novel)} (needed) \\ \addlinespace
2 & \textit{Hallam Foe (novel)} \newline Proposed: Jamie Bell; Hallam Foe; Did Jamie Bell star in a film adaptation of Hallam Foe?; When was the film adaptation of Hallam Foe released?; Who directed the film adaptation of Hallam Foe? & \textit{Jamie Bell} (needed) \\ \addlinespace
\bottomrule\end{tabularx}\end{center}
\noindent All pages needed are in the packet.

\paragraph{Example 2 (all pages found).}
HoVer ID 18bd6646 (not supported).

\noindent Pages needed: \textit{Baghdad ER}; \textit{Matthew O'Neill (filmmaker)}; \textit{The Ten-Year Lunch}. The hybrid search puts 2 of them in its packet: \textit{Matthew O'Neill (filmmaker)}; \textit{The Ten-Year Lunch}.

\begin{center}\small\begin{tabularx}{\textwidth}{@{}lXX@{}}\toprule
Step & Most recent page and proposed searches & Page added \\ \midrule
1 & \textit{Matthew O'Neill (filmmaker)} \newline Proposed: The Ten-Year Lunch; Matthew O'Neill; release date of documentary The Ten-Year Lunch; release date of HBO film Baghdad ER; did Matthew O'Neill direct The Ten-Year Lunch & \textit{The Ten-Year Lunch} (needed) \\ \addlinespace
2 & \textit{The Ten-Year Lunch} \newline Proposed: The Ten-Year Lunch; Matthew O'Neill; release date of The Ten-Year Lunch documentary; year Matthew O'Neill made Baghdad ER; when was the HBO film Baghdad ER released & \textit{Baghdad ER} (needed) \\ \addlinespace
3 & \textit{Baghdad ER} \newline Proposed: The Ten-Year Lunch; Baghdad ER; release date of The Ten-Year Lunch documentary; release date of Baghdad ER HBO film; year Matthew O'Neill directed Baghdad ER & \textit{About Baghdad} (not needed) \\ \addlinespace
\bottomrule\end{tabularx}\end{center}
\noindent All pages needed are in the packet.

\paragraph{Example 3 (a page missed).}
HoVer ID 19d77052 (not supported).

\noindent Pages needed: \textit{Casual Sex (song)}; \textit{Human Drama}; \textit{My Darkest Days}. The hybrid search puts 2 of them in its packet: \textit{Human Drama}; \textit{Casual Sex (song)}.

\begin{center}\small\begin{tabularx}{\textwidth}{@{}lXX@{}}\toprule
Step & Most recent page and proposed searches & Page added \\ \midrule
1 & \textit{Human Drama} \newline Proposed: Human Drama; Casual Sex; who released the song Casual Sex; how many constant guitarists did Human Drama have; was there only one constant guitarist in Human Drama & \textit{Casual Sex (song)} (needed) \\ \addlinespace
2 & \textit{Casual Sex (song)} \newline Proposed: My Darkest Days; Human Drama; Did My Darkest Days have only one constant guitarist?; Who were the guitarists in Human Drama besides Johnny Indovina?; How many studio albums did My Darkest Days release before Sick and Twisted Affair? & \textit{Mark Balderas} (not needed) \\ \addlinespace
3 & \textit{Mark Balderas} \newline Proposed: Human Drama; My Darkest Days; list of Human Drama guitarists throughout their history; did My Darkest Days have only one constant guitarist; guitarists for My Darkest Days band members & \textit{My Darkest Days (album)} (not needed) \\ \addlinespace
\bottomrule\end{tabularx}\end{center}
\noindent Not in the packet: \textit{My Darkest Days}.

\paragraph{How the searches succeeded or failed.}
The first claim links two films through an unnamed actor. From \emph{Jumper}, the model proposed Hayden Christensen and also the title \emph{Hallam Foe}. Following the title led to the novel's page and then to Jamie Bell. The second claim compares release dates. The search started with the filmmaker Matthew O'Neill and reached both documentaries, including \emph{Baghdad ER}, before adding an unrelated page. In the third case the task required the band behind a song. The model proposed the correct name, My Darkest Days, but selected a page about a musician from Human Drama and then the band's self-titled album. Finding the name did not guarantee selection of the correct page.

\section{Prompts, weights and seeds}\label{app:repro}

\subsection{Prompts}
Each language-model call consists of a system prompt, given below word for word as it stands in the code, a user message, and a JSON schema to which the answer is constrained. The user message of the judge is the claim followed by the numbered passages of the packet; of the extractor, the text of one passage; of the flat arms with the model in the loop, the claim, the passages found so far and, where candidates are picked or scored, the numbered candidates. The schemas are the obvious ones: a verdict from the allowed values and the numbers of the passages relied on; a relation from the list with two names and two years; an index, a query, lists of names and queries, or one score per candidate.

The extraction prompt for the generated corpus is given in its repaired form, which was used for worlds 4 to 6 and for the repeated extraction of worlds 1 to 3. The first form, used in the development run and for the 10,000-passage extraction in world 1, differed in two role descriptions, which read ``LOCATED\_IN: subject = city, object = the region it lies in.'' and ``HEADQUARTERED\_IN: subject = organisation, object = city of its head office.'', and limited the answer to 120 tokens where the repaired form allows 300.

\paragraph{Judge, generated corpus} (\texttt{hypergraph-judge/v3})
\begin{quote}\footnotesize
You check a claim against numbered passages from the registry of a fictional world. Use only the passages; you know nothing else about this world.\par Names. One entity is written in several ways. A city X also appears as City of X, X town or X municipality. A region X also appears as X region, X province or the X territory. A person appears with the full name, with an initial and the surname, as Dr and the surname, or as the surname alone. An organisation appears with its full name, its first word alone, as the ... group, or as initials. Treat these forms as the same entity; a different word is a different entity.\par Facts. An organisation has one founder, one head office and one leader at a time; a person has one birthplace; a city lies in one region; a region has one governor at a time. A claim may need several passages read together, each giving one link. A year in which a record was entered, reported, reviewed, noted or confirmed says nothing about when the fact held.\par Verdict. First find the passage, or the chain of passages, that states the asked fact for the claim's entity. SUPPORTS: the value found is the one the claim gives; for a dated claim the stated period covers the year. REFUTES: the fact is stated for the claim's entity but with a different value, for example the claim says a city lies in region A and a passage says it lies in region B; for a dated claim, a different office holder is stated for a period that covers the year. NEI: the fact, or a link of the chain, is not stated for the claim's entity at all, or no stated period covers the year.\par In 'cited', give the numbers of the passages you relied on.
\end{quote}

\paragraph{Addition to the judge prompt for the note of arm B3} (\texttt{hypergraph-judge-note/v1})
\begin{quote}\footnotesize
Index note. After the passages there may be a note from an index of the registry. It lists the passages that form a path of records from the claim's entities and says where that path ends or which record is absent. The index is built automatically and can be wrong or incomplete. Use the note to find the passages to read; decide from what the passages state.
\end{quote}

\paragraph{Extraction, generated corpus} (\texttt{hypergraph-extract/v4})
\begin{quote}\footnotesize
You read one short passage from a registry and record the one fact its first sentence states. Copy entity names exactly as written in the passage. Relations and their roles:\par FOUNDED\_BY: subject = organisation, object = its founder.\par BORN\_IN: subject = person, object = city of birth.\par LOCATED\_IN: subject = city, object = the region it lies in or is part of; the sentence may be written from the side of the region, which then contains or includes the city.\par HEADQUARTERED\_IN: subject = organisation, object = city of its head office, headquarters or main seat.\par LED\_BY: subject = organisation, object = its leader or chief executive; give the years.\par GOVERNED\_BY: subject = region, object = its governor; give the years.\par STUDIED\_IN: subject = person, object = city.\par BRANCH\_IN: subject = organisation, object = city of a branch office.\par ADVISED: subject = the adviser (person), object = organisation.\par TWINNED\_WITH: subject = city, object = city.\par EVENT: a fair, award, exhibition or profile about one entity; subject = that entity, object = null.\par OTHER: none of these.\par year\_from and year\_to are the years the stated office was held; year\_to is null when it is still held; both are null for every relation except LED\_BY and GOVERNED\_BY. Ignore the year in which a record was entered, reported, reviewed, noted or confirmed.
\end{quote}

\paragraph{Arm A6r: the model picks the next passage} (\texttt{hypergraph-bridge/v1})
\begin{quote}\footnotesize
You help to find the evidence for checking a claim, one step at a time. You get the claim, the passages found so far and numbered candidate passages. Pick the one candidate that states the next fact needed to check the claim, given what the found passages already state: usually a fact about an entity that a found passage names and the claim does not. Answer 0 if no candidate does, or if the found passages already settle the claim.
\end{quote}

\paragraph{Arm A7r: the model writes the next query} (\texttt{hypergraph-query/v1})
\begin{quote}\footnotesize
You help to find the evidence for checking a claim, one step at a time. You get the claim and the passages found so far. Write one short search query, a few words with the names and the kind of fact, that would find the next fact needed to check the claim and not yet stated in the passages: usually a fact about an entity that a found passage names and the claim does not. Answer with an empty query if the passages already settle the claim or nothing more can be looked for.
\end{quote}

\paragraph{Arm A8r: proposing entities and queries} (\texttt{hypergraph-bridge-rerank/v1})
\begin{quote}\footnotesize
You help to find the evidence for checking a claim. You get the claim and the passage found so far. Name up to two entities that the passage mentions and that the next fact needed for the claim is about, and write up to three short search queries for that next fact, each as subject, verb and object.
\end{quote}

\paragraph{Arm A8r: scoring the candidates} (\texttt{hypergraph-bridge-rerank/v1})
\begin{quote}\footnotesize
You rate candidate passages as the next piece of evidence for checking a claim. You get the claim, the passages found so far and numbered candidates. Give each candidate a score from 0 to 10: 10 if it states the fact that the claim needs next, given what the found passages already state; 0 if it is of no use for this claim. Return the scores in the order of the candidates.
\end{quote}

\paragraph{Judge, HoVer} (\texttt{hover-judge/v1})
\begin{quote}\footnotesize
You check a claim against numbered passages from an encyclopedia. Use only the passages; do not fill gaps from what you remember. The claim may need facts from several passages combined. A passage about the right entity can still fail to support the claim.\par Answer SUPPORTED only if the passages together establish every material assertion of the claim. Answer NOT\_SUPPORTED if they contradict the claim or if evidence needed to confirm it is missing. In 'cited', give the numbers of the passages you relied on.
\end{quote}

\paragraph{Entities of a paragraph, HoVer} (\texttt{hover-entities/v1})
\begin{quote}\footnotesize
You read one paragraph of an encyclopedia article. List the named entities it mentions: people, organisations, places, works, events. Copy each name as it is written, in the fullest form the paragraph uses. Do not list dates, numbers or common nouns. At most 15 names.
\end{quote}

\paragraph{Statements of a paragraph, HoVer} (\texttt{hover-statements/v1})
\begin{quote}\footnotesize
You read one paragraph of an encyclopedia article. List the facts it states as statements, each with a subject, a relation and an object. Subject and object are named entities (people, organisations, places, works, events) or dates, copied as written in their fullest form. The relation is a short verb phrase, such as 'directed', 'was born in', 'is a member of', 'starred in'. Replace a pronoun or a phrase like 'the film' by the name it refers to. At most 12 statements.
\end{quote}

\subsection{Path-score weights}
The weights $w_p$, $w_t$ and $w_h$ of the path score (Section~\ref{sec:pathsearch}) were chosen for each world, corpus size and graph on the 48 development claims of that world that have reference passages, as the first setting of the grid $w_p \in \{0.5, 1, 2\}$, $w_t \in \{0.5, 1\}$, $w_h \in \{0.05, 0.2, 0.5\}$ under which the best path most often contains every reference passage. The weight of the end term is 1 and that of the direction term 0.25 throughout. Table~\ref{tab:weights} gives the weights of the main run.

\begin{table}[ht]
\centering\small
\caption{Path-score weights chosen on development claims, main run (worlds 4 to 6), and the number of development claims whose best path contains every reference passage.}
\label{tab:weights}
\begin{tabular}{@{}rrlrrrl@{}}
\toprule
World & Passages & Graph & $w_p$ & $w_t$ & $w_h$ & Dev claims \\
\midrule
4 & 1,000 & curated & 0.5 & 0.5 & 0.05 & 48 of 48 \\
4 & 1,000 & extracted & 0.5 & 0.5 & 0.05 & 43 of 48 \\
4 & 10,000 & curated & 0.5 & 0.5 & 0.2 & 46 of 48 \\
4 & 10,000 & extracted & 1 & 0.5 & 0.5 & 41 of 48 \\
5 & 1,000 & curated & 0.5 & 0.5 & 0.05 & 48 of 48 \\
5 & 1,000 & extracted & 0.5 & 0.5 & 0.05 & 41 of 48 \\
5 & 10,000 & curated & 1 & 0.5 & 0.05 & 45 of 48 \\
5 & 10,000 & extracted & 1 & 0.5 & 0.2 & 42 of 48 \\
6 & 1,000 & curated & 0.5 & 0.5 & 0.05 & 48 of 48 \\
6 & 1,000 & extracted & 0.5 & 0.5 & 0.2 & 44 of 48 \\
6 & 10,000 & curated & 1 & 0.5 & 0.05 & 44 of 48 \\
6 & 10,000 & extracted & 0.5 & 0.5 & 0.2 & 40 of 48 \\
\bottomrule
\end{tabular}
\end{table}

The HoVer scoring weights were fixed. A check on 40 development claims motivated adding page titles to the statement graph. In the graph of names a chain scores the share of the claim's names it covers less 0.05 per paragraph, and a name in more than 40 paragraphs is not walked through. In the graph of statements a chain scores the cosine between the claim vector and the mean of its statement vectors, plus 0.3 times the share of the claim's names it touches, less 0.03 per statement.

\subsection{Seeds and fixed numbers}
The worlds are generated from the seeds 1 to 6 by a pseudo-random generator; the claims of world $s$ use the seed $7919s+1$. The corpus of a given size is the core passages followed by the first distractors of one fixed list, so the smaller corpus is contained in the larger. The language models run with seed 42 and temperature 0. The HoVer stores are sampled with seed 42. Bootstrap intervals use 10,000 draws with seed 20261205. Budgets: pool 40, packet 8, at most 20 pool places for passages nominated by a graph or a follow-up search, at most 4 reserved slots.

\subsection{Experiment records and availability}
\begin{table}[htbp]
\centering\small
\caption{Run identifiers and their roles. All identifiers share the prefix \texttt{hypergraph-}, shown here once.}
\label{tab:run-map}
\begin{tabularx}{\textwidth}{@{}lX@{}}
\toprule
Identifier after prefix & Evidence used in this paper \\
\midrule
\texttt{synthetic-20261205-v1} & Development, worlds 1--3, original extraction \\
\texttt{synthetic-ext10k-20261205-v1} & Development at 10,000 passages in world 1 \\
\texttt{synthetic-reextract-20261206-v1} & Revised extraction on development worlds \\
\texttt{confirm-20261206-v1} & Worlds 4--6, including follow-up judges and A8r \\
\texttt{confirm-ext10k-20261210-v1} & Extracted graph at 10,000 passages in worlds 4--6 \\
\texttt{hover-20261205-v1} & First Wikipedia cohort, 350 test claims \\
\texttt{hover-deep-20261206-v1} & Three and four pages, 400 claims, both graphs and additional judges \\
\texttt{submission-20261214-v1} & A8 control, rewrites, enlarged store, judge contrasts \\
\texttt{review-20261214-v1} & Second cross-encoder, path sensitivity and cost analysis \\
\bottomrule
\end{tabularx}
\end{table}

The manuscript sources include figures, prompts and result tables. We prepared a separate analysis package for deposit on Zenodo. It contains code, synthetic data, passage identifiers, packet membership, verdicts and call durations. The original data and documentation use CC BY 4.0 and the software uses the MIT licence. The package excludes the text of HoVer claims and Wikipedia passages. The HoVer stores draw on HoVer, HotpotQA and the FEVER Wikipedia dump.

\clearpage
\section{Detailed result tables}\label{app:tables}
\begin{table}[!htbp]
\centering\small
\caption{Corpus of 1,000 passages. Complete recovery (R, \% of 96 claims with reference passages per stratum, 288 in all) and verdict accuracy (A, \% of 120 claims per stratum, 360 in all). Eviction: reference passages all in the pool but not all in the packet, \% of 288. A1 and A2 were not judged.}
\label{tab:main1k}
\begin{tabularx}{\textwidth}{@{}Xrrrrrrrrr@{}}
\toprule
 & \multicolumn{2}{c}{Single-hop} & \multicolumn{2}{c}{Multi-hop} & \multicolumn{2}{c}{Temporal} & \multicolumn{2}{c}{All} & \\
Arm & R & A & R & A & R & A & R & A & Evict. \\
\midrule
A1 sparse & 95.8 & -- & 16.7 & -- & 94.8 & -- & 69.1 & -- & 8.0 \\
A2 dense & 95.8 & -- & 13.5 & -- & 92.7 & -- & 67.4 & -- & 6.9 \\
A4n hybrid, no re-ranker & 95.8 & 86.7 & 18.8 & 30.8 & 93.8 & 84.2 & 69.4 & 67.2 & 7.6 \\
A4 hybrid & 95.8 & 87.5 & 14.6 & 28.3 & 91.7 & 79.2 & 67.4 & 65.0 & 9.7 \\
A5 iterative flat, re-ranked & 95.8 & 86.7 & 14.6 & 28.3 & 91.7 & 79.2 & 67.4 & 64.7 & 10.8 \\
A5r iterative flat, reserved chain & 96.9 & 85.8 & 17.7 & 31.7 & 90.6 & 80.8 & 68.4 & 66.1 & 9.7 \\
\addlinespace
\multicolumn{10}{@{}l}{\textit{Curated graph}} \\
B1 graph, re-ranked & 95.8 & 86.7 & 14.6 & 27.5 & 91.7 & 80.0 & 67.4 & 64.7 & 32.6 \\
B2r graph, reserved path & 100.0 & 85.0 & 96.9 & 55.0 & 92.7 & 82.5 & 96.5 & 74.2 & 3.5 \\
B2 graph, reserved path, time pruning & 100.0 & 85.0 & 96.9 & 55.0 & 100.0 & 75.0 & 99.0 & 71.7 & 1.0 \\
B2g graph, reserved path, guarded pruning & 100.0 & 85.0 & 96.9 & 55.0 & 100.0 & 80.8 & 99.0 & 73.6 & 1.0 \\
\addlinespace
\multicolumn{10}{@{}l}{\textit{Extracted graph}} \\
B1 graph, re-ranked & 95.8 & 87.5 & 14.6 & 28.3 & 91.7 & 80.0 & 67.4 & 65.3 & 29.2 \\
B2r graph, reserved path & 96.9 & 85.8 & 88.5 & 54.2 & 91.7 & 82.5 & 92.4 & 74.2 & 4.2 \\
B2 graph, reserved path, time pruning & 96.9 & 85.8 & 88.5 & 54.2 & 100.0 & 75.0 & 95.1 & 71.7 & 1.4 \\
B2g graph, reserved path, guarded pruning & 96.9 & 85.8 & 88.5 & 54.2 & 100.0 & 80.8 & 95.1 & 73.6 & 1.4 \\
\addlinespace
G reference packet & 100.0 & 86.7 & 100.0 & 61.7 & 100.0 & 81.7 & 100.0 & 76.7 & 0.0 \\
\addlinespace
C claim only & 0.0 & 20.0 & 0.0 & 20.0 & 0.0 & 20.0 & 0.0 & 20.0 & 0.0 \\
\bottomrule
\end{tabularx}
\end{table}

\begin{table}[!htbp]
\centering\small
\caption{Correct verdicts by label, corpus of 1,000 passages: supported (S, of 48), refuted (R, of 48) and not enough information (N, of 24) in each stratum.}
\label{tab:labels}
\begin{tabularx}{\textwidth}{@{}Xrrrrrrrrr@{}}
\toprule
 & \multicolumn{3}{c}{Single-hop} & \multicolumn{3}{c}{Multi-hop} & \multicolumn{3}{c}{Temporal} \\
Arm & S & R & N & S & R & N & S & R & N \\
\midrule
A4 hybrid & 42/48 & 40/48 & 23/24 & 5/48 & 8/48 & 21/24 & 36/48 & 46/48 & 13/24 \\
B2r curated & 42/48 & 38/48 & 22/24 & 33/48 & 18/48 & 15/24 & 36/48 & 47/48 & 16/24 \\
B2 curated & 42/48 & 38/48 & 22/24 & 33/48 & 18/48 & 15/24 & 36/48 & 48/48 & 6/24 \\
B2r extracted & 41/48 & 40/48 & 22/24 & 29/48 & 19/48 & 17/24 & 36/48 & 47/48 & 16/24 \\
B2 extracted & 41/48 & 40/48 & 22/24 & 29/48 & 19/48 & 17/24 & 36/48 & 48/48 & 6/24 \\
G reference packet & 42/48 & 39/48 & 23/24 & 33/48 & 20/48 & 21/24 & 37/48 & 48/48 & 13/24 \\
B2g curated & 42/48 & 38/48 & 22/24 & 33/48 & 18/48 & 15/24 & 36/48 & 48/48 & 13/24 \\
B2g extracted & 41/48 & 40/48 & 22/24 & 29/48 & 19/48 & 17/24 & 36/48 & 48/48 & 13/24 \\
\bottomrule
\end{tabularx}
\end{table}

\begin{table}[!htbp]
\centering\small
\caption{Results at 10,000 passages with the same columns as Table~\ref{tab:main1k}. For each world we reused the first 1,000 extractions and processed the 9,000 additional passages. The other arms retain their original results.}
\label{tab:main10k}
\begin{tabularx}{\textwidth}{@{}Xrrrrrrrrr@{}}
\toprule
 & \multicolumn{2}{c}{Single-hop} & \multicolumn{2}{c}{Multi-hop} & \multicolumn{2}{c}{Temporal} & \multicolumn{2}{c}{All} & \\
Arm & R & A & R & A & R & A & R & A & Evict. \\
\midrule
A1 sparse & 92.7 & -- & 7.3 & -- & 84.4 & -- & 61.5 & -- & 5.6 \\
A2 dense & 90.6 & -- & 4.2 & -- & 85.4 & -- & 60.1 & -- & 4.5 \\
A4n hybrid, no re-ranker & 87.5 & 84.2 & 8.3 & 30.8 & 85.4 & 86.7 & 60.4 & 67.2 & 8.3 \\
A4 hybrid & 92.7 & 85.0 & 4.2 & 22.5 & 86.5 & 77.5 & 61.1 & 61.7 & 7.6 \\
A5 iterative flat, re-ranked & 92.7 & 85.0 & 4.2 & 22.5 & 86.5 & 77.5 & 61.1 & 61.7 & 9.7 \\
A5r iterative flat, reserved chain & 90.6 & 83.3 & 7.3 & 30.0 & 86.5 & 72.5 & 61.5 & 61.9 & 9.4 \\
\addlinespace
\multicolumn{10}{@{}l}{\textit{Curated graph}} \\
B1 graph, re-ranked & 93.8 & 85.0 & 4.2 & 26.7 & 87.5 & 80.0 & 61.8 & 63.9 & 38.2 \\
B2r graph, reserved path & 100.0 & 90.0 & 90.6 & 60.8 & 88.5 & 83.3 & 93.1 & 78.1 & 6.9 \\
B2 graph, reserved path, time pruning & 100.0 & 90.0 & 90.6 & 60.8 & 99.0 & 75.8 & 96.5 & 75.6 & 3.5 \\
B2g graph, reserved path, guarded pruning & 100.0 & 90.0 & 90.6 & 60.8 & 99.0 & 79.2 & 96.5 & 76.7 & 3.5 \\
\addlinespace
\multicolumn{10}{@{}l}{\textit{Extracted graph}} \\
B1 graph, re-ranked & 93.8 & 85.8 & 4.2 & 24.2 & 87.5 & 79.2 & 61.8 & 63.1 & 35.4 \\
B2r graph, reserved path & 96.9 & 90.0 & 81.2 & 54.2 & 87.5 & 82.5 & 88.5 & 75.6 & 8.7 \\
B2 graph, reserved path, time pruning & 96.9 & 90.0 & 81.2 & 54.2 & 99.0 & 76.7 & 92.4 & 73.6 & 4.9 \\
B2g graph, reserved path, guarded pruning & 96.9 & 90.0 & 81.2 & 54.2 & 99.0 & 81.7 & 92.4 & 75.3 & 4.9 \\
\addlinespace
G reference packet & 100.0 & 87.5 & 100.0 & 62.5 & 100.0 & 81.7 & 100.0 & 77.2 & 0.0 \\
\addlinespace
C claim only & 0.0 & 20.0 & 0.0 & 20.0 & 0.0 & 20.0 & 0.0 & 20.0 & 0.0 \\
\bottomrule
\end{tabularx}
\end{table}

\begin{table}[!htbp]
\centering\small
\caption{Verdict accuracy (\%) with the B2g packet, with the packet and the note (B3), and of the note read as a verdict by itself; paired difference in points with its 95\% interval and exact McNemar $p$.}
\label{tab:pathnote}
\begin{tabularx}{\textwidth}{@{}Xlrrrrrlr@{}}
\toprule
Graph, corpus & Stratum & $n$ & Packet & With note & Note & Diff. & Interval & $p$ \\
\midrule
Curated, 1,000 & single-hop & 120 & 85.0 & 96.7 & 99.2 & +11.7 & +5.8 to +18.3 & 0.001 \\
Curated, 1,000 & multi-hop & 120 & 55.0 & 94.2 & 100.0 & +39.2 & +30.8 to +48.3 & $<$0.001 \\
Curated, 1,000 & temporal & 120 & 80.8 & 94.2 & 99.2 & +13.3 & +6.7 to +20.0 & $<$0.001 \\
Curated, 1,000 & all & 360 & 73.6 & 95.0 & 99.4 & +21.4 & +16.9 to +25.8 & $<$0.001 \\
Extracted, 1,000 & single-hop & 120 & 85.8 & 91.7 & 92.5 & +5.8 & +0.0 to +11.7 & 0.092 \\
Extracted, 1,000 & multi-hop & 120 & 54.2 & 85.8 & 89.2 & +31.7 & +23.3 to +40.8 & $<$0.001 \\
Extracted, 1,000 & temporal & 120 & 80.8 & 92.5 & 93.3 & +11.7 & +5.0 to +19.2 & 0.003 \\
Extracted, 1,000 & all & 360 & 73.6 & 90.0 & 91.7 & +16.4 & +12.2 to +20.6 & $<$0.001 \\
Curated, 10,000 & single-hop & 120 & 90.0 & 96.7 & 99.2 & +6.7 & +1.7 to +11.7 & 0.021 \\
Curated, 10,000 & multi-hop & 120 & 60.8 & 90.8 & 99.2 & +30.0 & +21.7 to +38.3 & $<$0.001 \\
Curated, 10,000 & temporal & 120 & 79.2 & 95.8 & 99.2 & +16.7 & +10.0 to +24.2 & $<$0.001 \\
Curated, 10,000 & all & 360 & 76.7 & 94.4 & 99.2 & +17.8 & +13.6 to +21.9 & $<$0.001 \\
Extracted, 10,000 & single-hop & 120 & 90.0 & 96.7 & 97.5 & +6.7 & +1.7 to +11.7 & 0.021 \\
Extracted, 10,000 & multi-hop & 120 & 54.2 & 84.2 & 90.0 & +30.0 & +21.7 to +38.3 & $<$0.001 \\
Extracted, 10,000 & temporal & 120 & 81.7 & 94.2 & 95.0 & +12.5 & +5.8 to +20.0 & 0.002 \\
Extracted, 10,000 & all & 360 & 75.3 & 91.7 & 94.2 & +16.4 & +12.5 to +20.6 & $<$0.001 \\
\bottomrule
\end{tabularx}
\end{table}

\begin{table}[!htbp]
\centering\footnotesize\setlength{\tabcolsep}{4pt}
\caption{Paired differences in percentage points, with 95\% bootstrap intervals, the number of claims on which only the first or only the second arm succeeded, and the exact McNemar $p$. Setting: measure (R complete recovery, A accuracy), corpus size in thousands of passages, stratum.}
\label{tab:selected}
\begin{tabularx}{\textwidth}{@{}>{\raggedright\arraybackslash}Xllrrlrr@{}}
\toprule
What differs & Arms & Setting & $n$ & Diff. & Interval & Only & $p$ \\
\midrule
Reserved path, curated graph & B2r cur. $-$ B1 cur. & R, 1k, multi & 96 & +82.3 & +74.0 to +89.6 & 79 / 0 & $<$0.001 \\
Reserved path, curated graph & B2r cur. $-$ B1 cur. & R, 10k, multi & 96 & +86.5 & +79.2 to +92.7 & 83 / 0 & $<$0.001 \\
Reserved path, extracted graph & B2r ext. $-$ B1 ext. & R, 1k, multi & 96 & +74.0 & +64.6 to +82.3 & 71 / 0 & $<$0.001 \\
Reserved chain, flat iterative & A5r $-$ A5 & R, 1k, multi & 96 & +3.1 & +0.0 to +7.3 & 3 / 0 & 0.250 \\
Graph against flat nomination, curated & B2r cur. $-$ A5r & R, 1k, multi & 96 & +79.2 & +70.8 to +87.5 & 76 / 0 & $<$0.001 \\
Graph against flat nomination, extracted & B2r ext. $-$ A5r & R, 1k, multi & 96 & +70.8 & +61.5 to +79.2 & 68 / 0 & $<$0.001 \\
Extracted against curated graph & B2 ext. $-$ B2 cur. & R, 1k, multi & 96 & -8.3 & -15.6 to -2.1 & 2 / 10 & 0.039 \\
Time pruning & B2 cur. $-$ B2r cur. & R, 1k, temporal & 96 & +7.3 & +3.1 to +12.5 & 7 / 0 & 0.016 \\
Time pruning & B2 cur. $-$ B2r cur. & A, 1k, temporal & 120 & -7.5 & -13.3 to -1.7 & 3 / 12 & 0.035 \\
Curated graph against hybrid & B2 cur. $-$ A4 & A, 1k, multi & 120 & +26.7 & +15.8 to +37.5 & 42 / 10 & $<$0.001 \\
Extracted graph against hybrid & B2 ext. $-$ A4 & A, 1k, multi & 120 & +25.8 & +15.0 to +36.7 & 40 / 9 & $<$0.001 \\
Curated graph against hybrid & B2 cur. $-$ A4 & A, 1k, all & 360 & +6.7 & +2.2 to +11.4 & 49 / 25 & 0.007 \\
Extracted graph against hybrid & B2 ext. $-$ A4 & A, 1k, all & 360 & +6.7 & +2.2 to +11.1 & 47 / 23 & 0.006 \\
Curated graph against hybrid & B2 cur. $-$ A4 & A, 10k, all & 360 & +13.9 & +8.9 to +18.9 & 70 / 20 & $<$0.001 \\
Extracted against curated graph & B2 ext. $-$ B2 cur. & A, 1k, all & 360 & +0.0 & -2.2 to +2.2 & 9 / 9 & 1.000 \\
Re-ranker & A4 $-$ A4n & R, 10k, all & 288 & +0.7 & -2.4 to +3.8 & 12 / 10 & 0.832 \\
Re-ranker & A4 $-$ A4n & A, 10k, all & 360 & -5.6 & -9.4 to -1.7 & 15 / 35 & 0.007 \\
Reference packet against curated graph & G $-$ B2 cur. & A, 1k, all & 360 & +5.0 & +2.2 to +7.8 & 23 / 5 & $<$0.001 \\
Guard on pruning, curated & B2g cur. $-$ B2 cur. & A, 1k, temporal & 120 & +5.8 & +0.8 to +10.8 & 9 / 2 & 0.065 \\
Guard on pruning, extracted & B2g ext. $-$ B2 ext. & A, 1k, temporal & 120 & +5.8 & +1.7 to +10.8 & 8 / 1 & 0.039 \\
Guarded pruning against none, curated & B2g cur. $-$ B2r cur. & A, 1k, all & 360 & -0.6 & -1.7 to +0.6 & 1 / 3 & 0.625 \\
Guarded pruning against none, extracted & B2g ext. $-$ B2r ext. & A, 1k, all & 360 & -0.6 & -1.9 to +0.8 & 2 / 4 & 0.688 \\
Extracted against curated, guarded & B2g ext. $-$ B2g cur. & R, 1k, multi & 96 & -8.3 & -15.6 to -2.1 & 2 / 10 & 0.039 \\
Extracted against curated, guarded & B2g ext. $-$ B2g cur. & A, 1k, all & 360 & +0.0 & -2.5 to +2.5 & 10 / 10 & 1.000 \\
Extracted graph, guarded, against hybrid & B2g ext. $-$ A4 & A, 1k, all & 360 & +8.6 & +4.4 to +12.8 & 48 / 17 & $<$0.001 \\
\bottomrule
\end{tabularx}
\end{table}

\begin{table}[!htbp]
\centering\small
\caption{Flat arms without and with the language model in the loop, and the graph arms with a reserved path, at 1,000 passages. Complete recovery (R) and accuracy (A) in \%.}
\label{tab:flat}
\begin{tabularx}{\textwidth}{@{}Xrrrrrrrr@{}}
\toprule
 & \multicolumn{2}{c}{Single-hop} & \multicolumn{2}{c}{Multi-hop} & \multicolumn{2}{c}{Temporal} & \multicolumn{2}{c}{All} \\
Arm & R & A & R & A & R & A & R & A \\
\midrule
A4 hybrid & 95.8 & 87.5 & 14.6 & 28.3 & 91.7 & 79.2 & 67.4 & 65.0 \\
A5r iterative flat, reserved chain & 96.9 & 85.8 & 17.7 & 31.7 & 90.6 & 80.8 & 68.4 & 66.1 \\
A6r flat, model picks the chain & 95.8 & 84.2 & 33.3 & 41.7 & 95.8 & 80.8 & 75.0 & 68.9 \\
A7r flat, model writes the queries & 95.8 & 83.3 & 25.0 & 38.3 & 92.7 & 72.5 & 71.2 & 64.7 \\
A8r flat, ranked given the bridge & 95.8 & 86.7 & 34.4 & 45.0 & 91.7 & 80.8 & 74.0 & 70.8 \\
B2r extracted graph & 96.9 & 85.8 & 88.5 & 54.2 & 91.7 & 82.5 & 92.4 & 74.2 \\
B2r curated graph & 100.0 & 85.0 & 96.9 & 55.0 & 92.7 & 82.5 & 96.5 & 74.2 \\
\bottomrule
\end{tabularx}
\end{table}

\begin{table}[!htbp]
\centering\small
\caption{Development run, worlds 1 to 3, 1,000 passages, first extraction prompt; columns as in Table~\ref{tab:main1k}.}
\label{tab:dev1k}
\begin{tabularx}{\textwidth}{@{}Xrrrrrrrrr@{}}
\toprule
 & \multicolumn{2}{c}{Single-hop} & \multicolumn{2}{c}{Multi-hop} & \multicolumn{2}{c}{Temporal} & \multicolumn{2}{c}{All} & \\
Arm & R & A & R & A & R & A & R & A & Evict. \\
\midrule
A1 sparse & 96.9 & -- & 9.4 & -- & 90.6 & -- & 65.6 & -- & 9.0 \\
A2 dense & 97.9 & -- & 8.3 & -- & 91.7 & -- & 66.0 & -- & 5.9 \\
A4n hybrid, no re-ranker & 94.8 & 86.7 & 11.5 & 32.5 & 92.7 & 85.8 & 66.3 & 68.3 & 9.7 \\
A4 hybrid & 96.9 & 86.7 & 7.3 & 29.2 & 91.7 & 82.5 & 65.3 & 66.1 & 10.8 \\
A5 iterative flat, re-ranked & 96.9 & 86.7 & 7.3 & 30.0 & 91.7 & 81.7 & 65.3 & 66.1 & 11.8 \\
A5r iterative flat, reserved chain & 99.0 & 86.7 & 12.5 & 32.5 & 91.7 & 83.3 & 67.7 & 67.5 & 9.4 \\
\addlinespace
\multicolumn{10}{@{}l}{\textit{Curated graph}} \\
B1 graph, re-ranked & 96.9 & 85.8 & 8.3 & 30.8 & 91.7 & 83.3 & 65.6 & 66.7 & 34.4 \\
B2r graph, reserved path & 100.0 & 84.2 & 94.8 & 68.3 & 91.7 & 86.7 & 95.5 & 79.7 & 4.5 \\
B2 graph, reserved path, time pruning & 100.0 & 84.2 & 94.8 & 68.3 & 100.0 & 80.0 & 98.3 & 77.5 & 1.7 \\
\addlinespace
\multicolumn{10}{@{}l}{\textit{Extracted graph}} \\
B1 graph, re-ranked & 96.9 & 86.7 & 8.3 & 30.8 & 91.7 & 83.3 & 65.6 & 66.9 & 26.4 \\
B2r graph, reserved path & 97.9 & 85.0 & 61.5 & 55.0 & 91.7 & 85.0 & 83.7 & 75.0 & 8.3 \\
B2 graph, reserved path, time pruning & 97.9 & 85.0 & 61.5 & 55.0 & 99.0 & 75.0 & 86.1 & 71.7 & 5.9 \\
\addlinespace
G reference packet & 100.0 & 85.0 & 100.0 & 70.8 & 100.0 & 85.0 & 100.0 & 80.3 & 0.0 \\
\addlinespace
C claim only & 0.0 & 20.0 & 0.0 & 20.0 & 0.0 & 20.0 & 0.0 & 20.0 & 0.0 \\
\bottomrule
\end{tabularx}
\end{table}

\begin{table}[!htbp]
\centering\small
\caption{The stored packets at 1,000 passages judged by three models: verdict accuracy (\%) on multi-hop claims and on all claims, with the complete recovery of each arm.}
\label{tab:rejudge}
\begin{tabularx}{\textwidth}{@{}Xrrrrrrr@{}}
\toprule
 & & \multicolumn{3}{c}{Multi-hop} & \multicolumn{3}{c}{All} \\
Arm & Recovery & 9B & 27B & Qwen~4 & 9B & 27B & Qwen~4 \\
\midrule
A4 hybrid & 67.4 & 28.3 & 35.8 & 30.8 & 65.0 & 66.4 & 62.2 \\
B1 extracted graph, re-ranked & 67.4 & 28.3 & 35.0 & 31.7 & 65.3 & 66.7 & 62.8 \\
B2g extracted graph, reserved path & 95.1 & 54.2 & 73.3 & 66.7 & 73.6 & 80.0 & 74.7 \\
B2g curated graph, reserved path & 99.0 & 55.0 & 80.0 & 73.3 & 73.6 & 82.2 & 76.7 \\
G reference packet & 100.0 & 61.7 & 80.0 & 71.7 & 76.7 & 81.7 & 76.1 \\
C claim only & 0.0 & 20.0 & 20.0 & 20.0 & 20.0 & 20.0 & 20.0 \\
\bottomrule
\end{tabularx}
\end{table}

\begin{table}[!htbp]
\centering\small
\caption{HoVer claims that need three or four pages, 400 test claims. Complete recovery (R) and verdict accuracy (A) in \%; pool recall over all claims.}
\label{tab:hover-deep}
\begin{tabularx}{\textwidth}{@{}Xrrrrrrr@{}}
\toprule
 & \multicolumn{2}{c}{3 pages} & \multicolumn{2}{c}{4 pages} & \multicolumn{2}{c}{All} & Pool \\
Arm & R & A & R & A & R & A & recall \\
\midrule
A4n hybrid, no re-ranker & 54.5 & 61.5 & 21.5 & 60.0 & 38.0 & 60.8 & 66.8 \\
A4 hybrid & 60.0 & 63.5 & 19.5 & 59.5 & 39.8 & 61.5 & 66.8 \\
A5 iterative flat, re-ranked & 60.0 & 61.5 & 19.5 & 59.5 & 39.8 & 60.5 & 73.2 \\
A5r iterative flat, reserved chain & 63.0 & 61.0 & 20.0 & 57.5 & 41.5 & 59.2 & 73.2 \\
A8r flat, ranked given the bridge & 89.5 & 62.0 & 55.0 & 65.5 & 72.2 & 63.7 & 83.5 \\
B1 graph, re-ranked & 60.5 & 61.5 & 20.5 & 58.5 & 40.5 & 60.0 & 84.0 \\
B2r graph, reserved chain & 66.0 & 62.5 & 32.5 & 60.0 & 49.2 & 61.3 & 84.0 \\
G reference packet & 100.0 & 61.5 & 100.0 & 67.5 & 100.0 & 64.5 & 100.0 \\
C claim only & 0.0 & 50.0 & 0.0 & 50.0 & 0.0 & 50.0 & 0.0 \\
\bottomrule
\end{tabularx}
\end{table}

\begin{table}[!htbp]
\centering\small
\caption{HoVer claims that need three or four pages, 400 test claims: complete recovery (\%) of the graph of names, the graph of statements and the flat arms, and pool recall.}
\label{tab:hover-typed}
\begin{tabularx}{\textwidth}{@{}Xrrrr@{}}
\toprule
Arm & 3 pages & 4 pages & All & Pool recall \\
\midrule
A4 hybrid & 60.0 & 19.5 & 39.8 & 66.8 \\
B1 graph of names, re-ranked & 60.5 & 20.5 & 40.5 & 84.0 \\
B2r graph of names, reserved chain & 66.0 & 32.5 & 49.2 & 84.0 \\
B1t statement graph, re-ranked & 60.0 & 19.5 & 39.8 & 71.2 \\
B2t statement graph, reserved chain & 65.5 & 25.0 & 45.2 & 71.2 \\
A8r flat, ranked given the bridge & 89.5 & 55.0 & 72.2 & 83.5 \\
\bottomrule
\end{tabularx}
\end{table}

\begin{table}[!htbp]
\centering\small
\caption{HoVer claims that need three or four pages: the stored packets judged by three models (Q4: Qwen~4). Verdict accuracy (\%), with the complete recovery of each arm over all claims.}
\label{tab:rejudge-hover}
\begin{tabularx}{\textwidth}{@{}Xrrrrrrrrrr@{}}
\toprule
 & & \multicolumn{3}{c}{3 pages} & \multicolumn{3}{c}{4 pages} & \multicolumn{3}{c}{All} \\
Arm & Rec. & 9B & 27B & Q4 & 9B & 27B & Q4 & 9B & 27B & Q4 \\
\midrule
A4 hybrid & 39.8 & 63.5 & 67.0 & 65.5 & 59.5 & 59.0 & 57.5 & 61.5 & 63.0 & 61.5 \\
B1 graph of names, re-ranked & 40.5 & 61.5 & 68.0 & 66.0 & 58.5 & 61.0 & 58.0 & 60.0 & 64.5 & 62.0 \\
B2r graph of names, reserved chain & 49.2 & 62.5 & 70.5 & 66.5 & 60.0 & 63.5 & 59.5 & 61.3 & 67.0 & 63.0 \\
A8r flat, ranked given the bridge & 72.2 & 62.0 & 73.0 & 70.0 & 65.5 & 72.5 & 65.5 & 63.7 & 72.8 & 67.8 \\
G reference paragraphs & 100.0 & 61.5 & 75.0 & 71.0 & 67.5 & 74.5 & 72.0 & 64.5 & 74.8 & 71.5 \\
C claim only & 0.0 & 50.0 & 50.0 & 50.0 & 50.0 & 50.0 & 50.0 & 50.0 & 50.0 & 50.0 \\
\bottomrule
\end{tabularx}
\end{table}

\begin{table}[!htbp]
\centering\small
\caption{HoVer claims that need three or four pages: the stored packets judged by the 9B judge and the two larger judges without and with reasoning (+r). Verdict accuracy (\%).}
\label{tab:rejudge-think-hover}
\begin{tabularx}{\textwidth}{@{}Xrrrrrrrrr@{}}
\toprule
 & \multicolumn{4}{c}{4 pages} & \multicolumn{5}{c}{All} \\
Arm & 27B & 27B+r & Q4 & Q4+r & 9B & 27B & 27B+r & Q4 & Q4+r \\
\midrule
A4 hybrid & 59.0 & 59.5 & 57.5 & 60.0 & 61.5 & 63.0 & 65.5 & 61.5 & 64.5 \\
B1 graph of names, re-ranked & 61.0 & 61.0 & 58.0 & 61.5 & 60.0 & 64.5 & 66.8 & 62.0 & 65.2 \\
B2r graph of names, reserved chain & 63.5 & 65.5 & 59.5 & 64.0 & 61.3 & 67.0 & 70.0 & 63.0 & 68.8 \\
A8r flat, ranked given the bridge & 72.5 & 75.0 & 65.5 & 73.0 & 63.7 & 72.8 & 78.5 & 67.8 & 76.2 \\
G reference paragraphs & 74.5 & 82.5 & 72.0 & 81.0 & 64.5 & 74.8 & 82.5 & 71.5 & 80.2 \\
C claim only & 50.0 & 50.0 & 50.0 & 50.0 & 50.0 & 50.0 & 50.0 & 50.0 & 50.0 \\
\bottomrule
\end{tabularx}
\end{table}

\begin{table}[!htbp]
\centering\small
\caption{Correct HoVer verdicts out of 200 per label on the same 400 claims. S denotes supported and N denotes not supported. The last two columns use reasoning and a longer answer budget.}
\label{tab:hover-by-label}
\begin{tabular}{@{}lrrrrrr@{}}
\toprule
& \multicolumn{2}{c}{9B} & \multicolumn{2}{c}{27B} & \multicolumn{2}{c}{27B with reasoning} \\
Arm & S & N & S & N & S & N \\
\midrule
A4 hybrid & 87 & 159 & 69 & 183 & 73 & 189 \\
B2r name graph & 94 & 151 & 95 & 173 & 94 & 186 \\
A8r model-guided flat & 103 & 152 & 118 & 173 & 126 & 188 \\
G reference & 113 & 145 & 125 & 174 & 145 & 185 \\
\bottomrule
\end{tabular}
\end{table}

\begin{table}[!htbp]
\centering\small
\caption{Complete sets in the pool and in the eight selected passages. Within each pair of arms the first ranks all passages independently and the second reserves the path first. A4 has no reservation.}
\label{tab:bge}
\begin{tabularx}{\linewidth}{@{}Xlrrr@{}}
\toprule
Cohort & Arms & Pool & MiniLM & BGE \\
\midrule
Generated (96) & A4 & 31 & 14 & 23 \\
 & B1 / B2r & 89 & 14 / 85 & 24 / 85 \\
HoVer (400) & A4 & 267 & 159 & 218 \\
 & B1 / B2r & 336 & 162 / 197 & 237 / 246 \\
 & A8 / A8r & 334 & 161 / 289 & 241 / 307 \\
\bottomrule
\end{tabularx}
\end{table}

\begin{table}[!htbp]
\centering\small
\caption{Retrieval model time and complete multi-hop recovery. Index time is the sum of extraction call durations per build. Query time is the mean sum of search call durations per claim. A zero denotes no language-model call at that stage.}
\label{tab:cost}
\begin{tabularx}{\textwidth}{@{}Xlrrr@{}}
\toprule
Store & Method & Index (min) & Query (s) & Recovery (\%) \\
\midrule
Generated, 1,000 & B2r statements & 23.4 & 0 & 88.5 \\
 & A8r flat & 0 & 5.4 & 34.4 \\
HoVer, 3,551 & B2r names & 92.4 & 0 & 49.2 \\
 & A8r flat & 0 & 14.5 & 72.2 \\
\bottomrule
\end{tabularx}
\end{table}
\end{document}